\documentclass[aps,prx,reprint,superscriptaddress,amsmath,amssymb,longbibliography,floatfix]{revtex4-2}
\usepackage{graphicx,bm,mathtools,textcomp}
\usepackage[dvipsnames]{xcolor}
\usepackage[colorlinks=true,allcolors=blue]{hyperref}
\usepackage{eso-pic}
\newcommand{\avg}[1]{\left\langle #1 \right\rangle}
\newcommand{\avgTS}[1]{\left\langle #1 \right\rangle_{\ddagger}}
\newcommand{\kB}{k_{\mathrm{B}}}
\newcommand{\Tr}{\operatorname{Tr}}
\newcommand{\permil}{\text{\textperthousand}}
\newcommand{\K}{K$^{+}$}
\newcommand{\Kl}{$^{39}$K}
\newcommand{\Kh}{$^{41}$K}
\newcommand{\Lw}{L_{\mathrm{w}}}
\newcommand{\Lts}{L^{\ddagger}}
\newcommand{\einert}{\varepsilon_{\mathrm{inert}}}
\newcommand{\eq}{\varepsilon_{\mathrm{q}}}
\newcommand{\ech}{\varepsilon_{\mathrm{ch}}}
\newcommand{\ecav}{\varepsilon_{\mathrm{cav}}}
\newcommand{\wf}{w_{\mathrm{f}}}

\newcommand{\pend}[1]{#1}
\newcommand{\muK}{\pend{0.061\pm0.012}}        
\newcommand{\eK}{\pend{3.1\pm0.6}}             
\newcommand{\eKc}{\pend{3.1}}                  
\newcommand{\eKerr}{\pend{0.6}}
\newcommand{\koRange}{\pend{2.2\text{--}3.1}}  
\newcommand{\koLo}{\pend{2.2}}
\newcommand{\koHi}{\pend{3.1}}
\newcommand{\chRange}{\pend{1.2\text{--}3.1}}  
\newcommand{\chLo}{\pend{1.2}}
\newcommand{\chHi}{\pend{3.1}}
\newcommand{\shRange}{\pend{1.3\text{--}2.4}}  
\newcommand{\shLo}{\pend{1.3}}
\newcommand{\shHi}{\pend{2.4}}
\newcommand{\hfLo}{\pend{1.7}}                 
\newcommand{\hfHi}{\pend{2.7}}
\newcommand{\fMax}{\pend{0.61}}                
\newcommand{\qBare}{\pend{7}}                  
\newcommand{\qMax}{\pend{30}}                  

\newcommand{\dnor}{\partial_{\mathrm{nor}}}
\newcommand{\gtan}{\nabla_{\!\mathrm{tan}}}
\newcommand{\Pnor}{P_{\mathrm{nor}}}
\newcommand{\rev}[1]{#1}

\begin{document}
\title{Quantum and inertial origins of isotope fractionation in ion channels}
\author{Gad Frenkel}
\email{gadyf@ruppin.ac.il}
\affiliation{Faculty of Engineering, Ruppin Academic Center, Emek-Hefer 40250, Israel}
\author{Yuval Ben-Abu}
\email{yuvalb@sapir.ac.il}
\affiliation{Faculty of Technologies, Sapir Academic College, Sderot, Hof Ashkelon 79165, Israel}
\date{\today}

\begin{abstract}
Classical physics predicts no isotope separation at equilibrium, and none in overdamped motion with mass-independent
friction. Yet cells and their surroundings differ in the \Kh/\Kl{} ratio by about $0.2$--$1.2\permil$, and ion
channels are thought to contribute. We show that the isotope effect of ion permeation has two parts, a quantum
correction from zero-point motion and an inertial part from classical barrier crossing, and that both can be estimated
from classical molecular dynamics. The two parts behave differently when ions move together through a pore. The inertial
part of one labelled ion is diluted by its share of the motion, while the quantum part is not. For a concerted step of
two ions in the selectivity filter of the potassium channel TREK-1, the inertial part is $+\eK\permil$ in favour of the
light isotope. The quantum part lies between $-0.9\permil$ and $0$ on the four dividing surfaces we evaluated. These
values hold for one transition at $0$~mV in one force field; a second force field gives an inertial part too uncertain
to test them. If this step and diffusion in the water-filled cavity limit the rate, the channel effect is about
$\chRange\permil$. Ion entry into the filter, which was not computed, or a larger cavity effect close to the filter
could raise it. We propose an efflux measurement that would test the channel effect directly.
\end{abstract}
\maketitle

\section{Introduction}\label{sec:intro}

Two isotopes of an element move on the same potential-energy surface and differ only in mass. In classical statistical
mechanics this difference cannot be seen at equilibrium: the momenta integrate out of the canonical distribution, and
the distribution of positions does not depend on the mass. It also cannot be seen in overdamped motion with
mass-independent friction, because the Smoluchowski equation then does not contain the mass at all. A measured isotope
separation is therefore informative. It comes either from quantum mechanics, at leading order $\hbar^{2}$, or from
classical dynamics that the simple overdamped picture leaves out.

Living cells separate isotopes. Potassium has two stable isotopes, \Kl{} and \Kh, and modern mass spectrometry resolves
their ratio to about $0.05\permil$. \rev{In the green alga \textit{Chlamydomonas} the \Kh/\Kl{} ratio is $1.2\permil$ lower
than in its medium.} Higgins \textit{et al.}\ attributed this to uptake through ion channels and argued that pumps and
co-transporters fractionate little~\cite{Higgins2022Stable}. \rev{In most vertebrate tissues the ratio in cells is higher than in plasma}, by about
$0.2$--$0.7\permil$~\cite{Higgins2022Stable,Tacail2023Diet,Ji2026Potassium}. For lithium, a single type of membrane
transporter separates the isotopes by $10$--$15\permil$~\cite{Poet2023Biological}. \rev{Higgins \textit{et al.}\ proposed
that such isotope effects could be tested with molecular dynamics simulations~\cite{Higgins2022Stable}. To our
knowledge, a theory that connects the structure and dynamics of a transport protein to its isotope effect has not been
developed. For channels, the available estimates rest on the isotope effect of ion desolvation in water, about
$1$--$2.7\permil$ from experiments and simulations~\cite{Hofmann2012Ion}, with which Higgins \textit{et al.}\ compared
the channel effect~\cite{Higgins2022Stable}.}

A natural guess is that the effect is quantum mechanical, since tunnelling and coherence have been proposed for ions in
the narrow selectivity filter of a channel~\cite{Vaziri2010Quantum,March2018Coulomb}. For \K{} at $310$~K these
mechanisms are negligible. The thermal de Broglie wavelength is $0.16$~\AA, much smaller than the distance of about
$3$~\AA{} between binding sites. Tunnelling through a barrier of a few $\kB T$ is suppressed by a factor of order
$10^{-17}$, and the environment destroys coherence within $10^{-15}$~s (Supplemental Material~\cite{SM}, Sec.~S1). The
quantum effect that survives is the zero-point, or Wigner--Kirkwood, correction to free
energies~\cite{Wigner1932Quantum,Kirkwood1933Quantum,Bigeleisen1947Calculation}. Its relative size is
$(\beta\hbar\omega)^{2}/24$ for a vibration of angular frequency $\omega$, with $\beta=1/\kB T$. It is tiny for one ion
species, but it differs between isotopes, and an isotope ratio measures exactly this difference.

The other possible origin is classical. The mass can enter a classical rate through the inertia of barrier crossing, and
through any dependence of the friction on the mass of the moving ion. We call this whole classical-dynamical part
\emph{inertial} for short, although it includes the friction term. An isotope effect is then the sum of a quantum part
and an inertial part, and this division involves no approximation.

\begin{figure*}
\includegraphics[width=\textwidth]{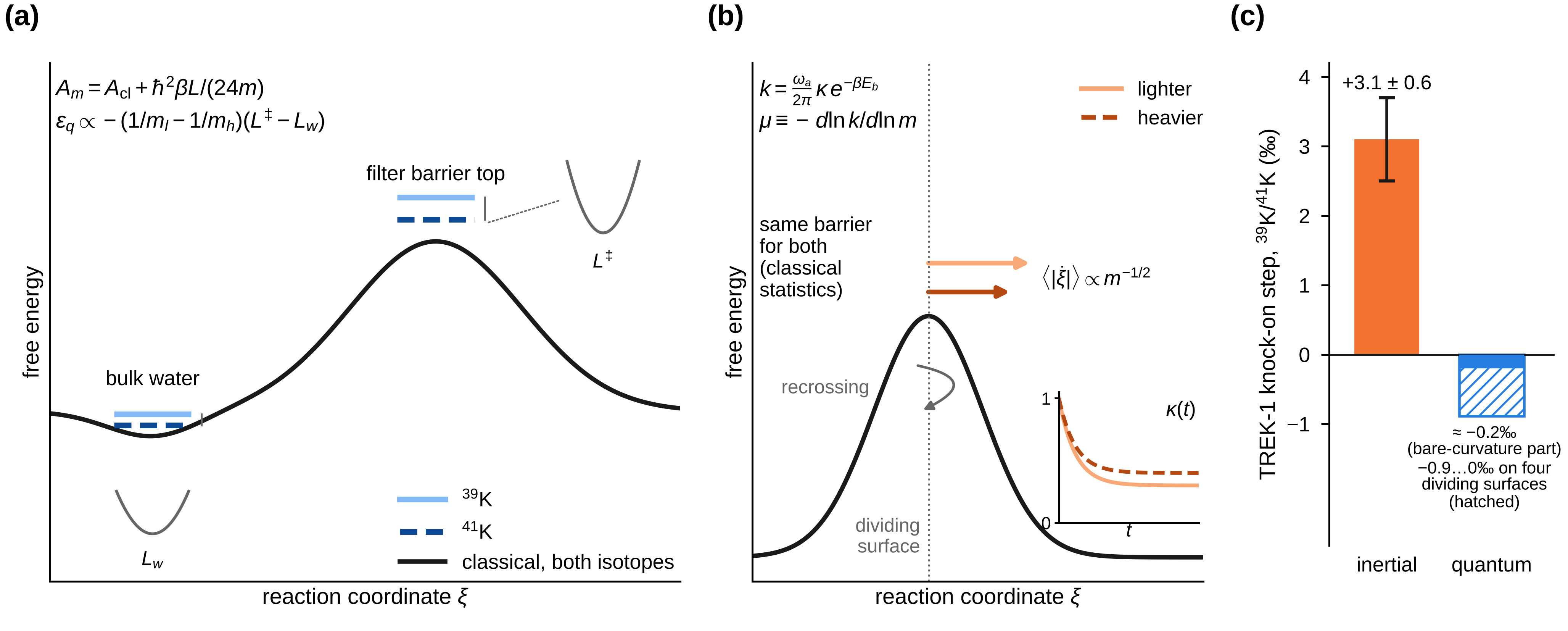}
\caption{\label{fig:parts}The two parts of the isotope effect of barrier crossing. (a)~Quantum part. Both isotopes move
on the same classical free-energy profile (black). The leading quantum correction raises the free energy of each isotope
by $\hbar^{2}\beta L/(24m)$, where the stiffness $L$ is the summed curvature of the potential felt by the ion
[Eq.~\eqref{eq:WK}]. The shift is larger for \Kl{} (light blue, solid) than for \Kh{} (dark blue, dashed), and the
splitting grows with the stiffness. In the case drawn, the barrier top is stiffer than water ($\Lts>\Lw$), which favours
the heavy isotope [Eq.~\eqref{eq:epsj}]. (b)~Inertial part. \rev{The rate is $k=(\omega_a/2\pi)\,\kappa\,e^{-\beta E_b}$, with $\omega_a$ the attempt frequency in the
reactant well and $E_b$ the barrier height.} The classical barrier is the same for both isotopes, and the
mass enters only through the dynamics. The lighter ion crosses the dividing surface faster, and part of the trajectories
recross it. Inset: the transmission coefficient $\kappa(t)$, the fraction of crossings that survive recrossing, settles
on a plateau that is higher for the heavier ion. This lowers the mass exponent $\mu$ below its value without recrossing.
(c)~Results for the knock-on step of TREK-1 (Amber14 force field, $0$~mV); positive values favour \Kl. Orange: inertial
part, $+\eK\permil$ (standard error). Solid blue: quantum part from the mean curvature at the barrier top, about
$-0.2\permil$. Hatched: values of the full quantum part on four dividing surfaces, $-0.9$ to $0\permil$; this is a
spread, not a bound. Panels (a) and (b) are schematic, with exaggerated splittings.}
\end{figure*}

\begin{figure*}
\includegraphics[width=0.82\textwidth]{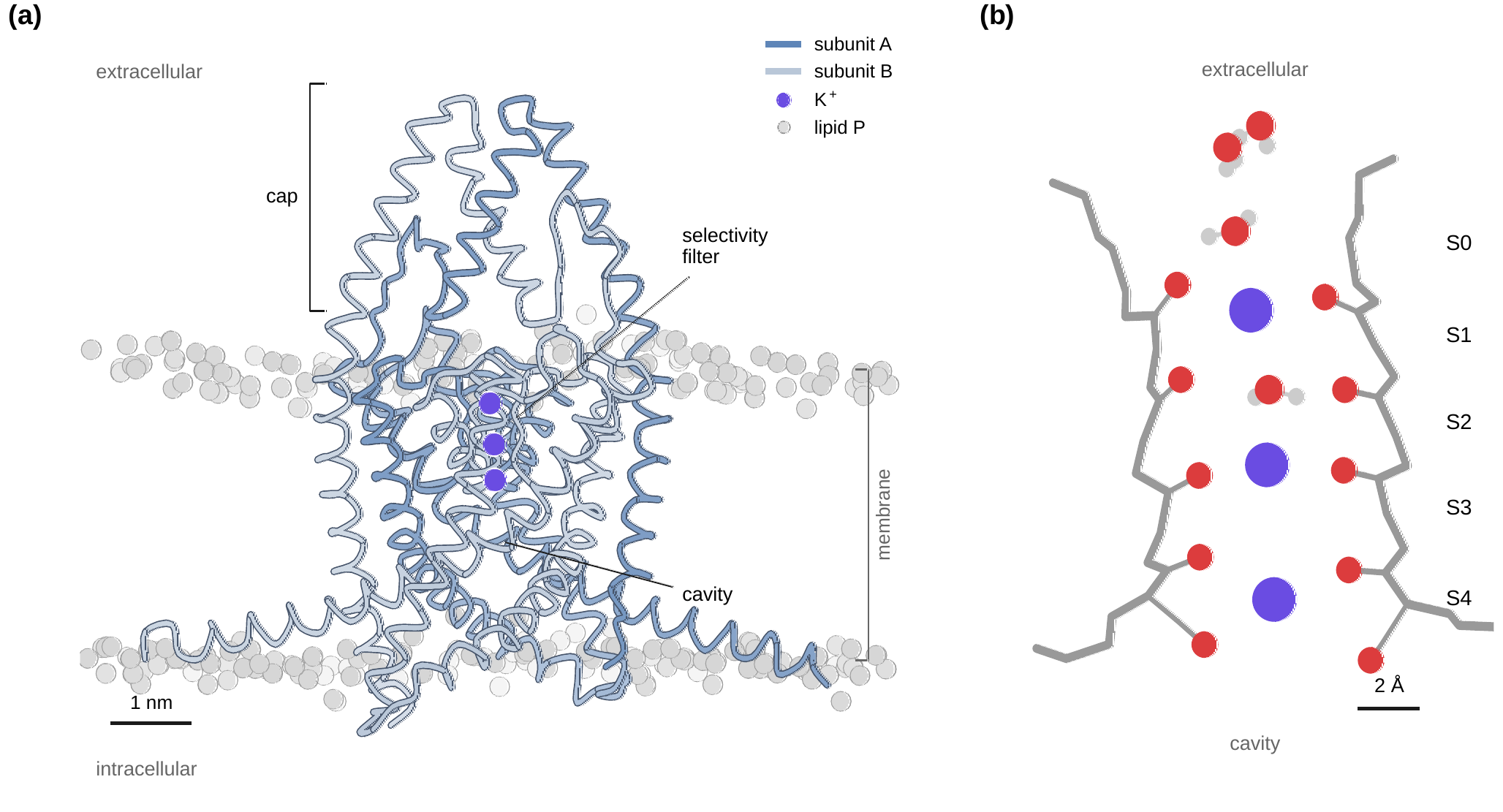}
\caption{\label{fig:trek}The potassium channel TREK-1 and its selectivity filter. (a)~Mouse TREK-1 (Protein Data Bank
entry 6CQ6, one tint per subunit) in the membrane. Grey spheres: lipid phosphorus atoms; violet spheres: the three \K{}
in the filter. (b)~Close-up of the filter, cut through the pore axis, with the backbone and the carbonyl oxygens (red)
of residues 142--145 of two subunits. The frame is a simulation configuration on the dividing surface of the knock-on
step (Amber14, $0$~mV). The site labels mark the binding sites, the cages between successive rings of oxygens.}
\end{figure*}

In this paper we ask how large the isotope effect of a \K{} channel is, and which of the two parts it comes from
(Fig.~\ref{fig:parts}). We develop the theory in Sec.~\ref{sec:theory}. It yields the quantum part from the fluctuations
of the force on an ion in a classical simulation, and the inertial part from the mass dependence of classical barrier
crossing. The theory also covers the situation that is typical of \K{} channels, in which several ions move together.
Such a collective step is called a \emph{knock-on}. We then apply the theory to the two-pore-domain potassium channel
TREK-1 (Fig.~\ref{fig:trek}), using molecular dynamics (MD) simulations (Secs.~\ref{sec:model}
and~\ref{sec:results}). Section~\ref{sec:cell} connects the results to measurements on cells, and
Sec.~\ref{sec:limits} discusses their limits.

For the knock-on step we find an inertial part of $+\eK\permil$, where a positive sign means that the light isotope
passes faster. The quantum part is smaller and has the opposite sign or vanishes: it lies between $-0.9\permil$ and $0$
on the four surfaces we evaluated. Both refer to one model transition at $0$~mV in one force field. This transition has
not been shown to be the step that carries the current under voltage. If this step and diffusion in the water-filled
cavity below the filter are what limit the rate, the channel effect lies between about $\chLo$ and $\chHi\permil$.

\paragraph*{What is known and what is new.}
We build on known tools. They are the Wigner--Kirkwood expansion and its force-variance form, the rate theories of
Kramers~\cite{Kramers1940Brownian}, Grote and Hynes~\cite{Grote1980Stable}, and Langer~\cite{Langer1969Statistical}, and
the analysis of multi-step reactions in enzyme kinetics~\cite{Northrop1975Steady,Cleland2005Use}. Mean force constants
from simulation are the standard route to equilibrium isotope fractionation in
geochemistry~\cite{Kowalski2011Prediction,Zeng2019Ab}, and path-integral estimators give the full quantum
result~\cite{Ceriotti2013Efficient,Cheng2014Direct}. Several of our statements have classical roots. For a pore that
holds one ion, the isotope effect does not depend on concentration and the energies of the binding sites drop out; both
are known properties of competitive isotope effects in enzymes~\cite{Northrop1975Steady,Cleland2005Use}. That the
quantum part of one atom depends only on its own force constants is the additivity of the Bigeleisen--Mayer
partition-function ratio~\cite{Bigeleisen1947Calculation}. That the transition-state part of the inertial effect is
diluted by the share of the atom in the reaction coordinate goes back to Bigeleisen and
Wolfsberg~\cite{Bigeleisen1957Theoretical}.

We add the following. (i)~The dilution of the inertial part in a moving column of ions holds with friction, through the
kinetic-energy share of the labelled ion in the unstable mode of Langer's theory. (ii)~On a planar dividing surface the
$\hbar^{2}$ correction takes a form that depends on the surface, and we obtain it from the forces of biased simulations.
(iii)~The weights that combine the steps of a channel depend on voltage, and in a pore with several ions the binding
sites no longer drop out completely. (iv)~Simulations give both parts at the knock-on barrier of TREK-1, and the mass
dependence of \K{} mobility in water and in the channel cavity. To our knowledge, the size of the isotope fractionation
inside an ion channel has not been reported before. A recent continuum-electrostatics preprint on the TRPM7 channel
reports only the direction of the quantum effect for Mg, Ca, and Li isotopes, without values~\cite{Li2026Nuclear}.

\section{Theory}\label{sec:theory}

We label the light and the heavy isotope by subscripts $l$ and $h$. For potassium these are \Kl{} and \Kh. The isotope
effect of a flux $J$ out of a reservoir with concentration $c$ is
\begin{equation}
\varepsilon\equiv\ln\frac{J_l}{J_h}-\ln\frac{c_l}{c_h}. \label{eq:eps}
\end{equation}
It is a dimensionless number, and we quote $1000\,\varepsilon$ in per mil ($\permil$). A positive $\varepsilon$ means
that the light isotope is favoured. We define $\varepsilon$ for one-way (unidirectional) fluxes, with $c$ taken in the
compartment from which the flux starts. Table~\ref{tab:symbols} collects the main symbols.

\begin{table}
\caption{\label{tab:symbols}Main symbols. All isotope effects are positive when the light isotope is favoured.}
\begin{ruledtabular}
\begin{tabular}{lp{0.70\columnwidth}}
Symbol & Meaning \\ \hline
\rule{0pt}{2.6ex}$\varepsilon$ & isotope effect of a one-way flux or of one step [Eq.~\eqref{eq:eps}] \\
$L$, $\Lw$, $\Lts$ & stiffness: summed curvature of the potential felt by the ion; in bulk water; at a barrier top \\
$\eq$ & quantum part of $\varepsilon$, from $\Lts-\Lw$ \\
$\xi$, $W(\xi)$ & reaction coordinate; free-energy profile along it \\
$m_\xi$ & effective mass of $\xi$ \\
$\kappa$ & transmission coefficient: fraction of crossings that survive recrossing \\
$\mu$ & mass exponent of a rate, $-d\ln k/d\ln m$ \\
$\einert$ & inertial part of $\varepsilon$, $\mu\ln(m_h/m_l)$ \\
$s_t$ & share of a labelled ion in the kinetic energy of a collective step [Eq.~\eqref{eq:dilution}] \\
$w_j$, $\wf$ & share of the rate limitation in step $j$; in the filter \\
$\ech$ & isotope effect of the whole channel [Eq.~\eqref{eq:weighted}] \\
$\beta_D$ & mass exponent of diffusion, $-d\ln D/d\ln m$ \\
$\ecav$ & isotope effect of diffusion in the cavity \\
$\Delta_{\mathrm{cell}}$ & isotope offset between medium and cell [Eq.~\eqref{eq:cell}] \\
\end{tabular}
\end{ruledtabular}
\end{table}

\subsection{The quantum part from force fluctuations}\label{sec:quantum}

Consider an ion of mass $m$ in some environment, for example water, a binding site, or a barrier top. Let $U$ be the
potential energy of all nuclei. It is the same for both isotopes. The Wigner--Kirkwood expansion of the free energy
$A_m$ in powers of $\hbar$ gives~\cite{Wigner1932Quantum,Kirkwood1933Quantum}
\begin{equation}
\begin{split}
A_m&=A_{\mathrm{cl}}+\frac{\hbar^{2}\beta}{24m}L+\mathcal{O}(\hbar^{4}),\\
L&\equiv\avg{\nabla^{2}U}=\beta\avg{|\nabla U|^{2}}.
\end{split} \label{eq:WK}
\end{equation}
Here $A_{\mathrm{cl}}$ is the classical value. Its mass dependence comes from the momenta alone, is the same in every
environment, and cancels from all isotope effects. The gradient $\nabla$ acts on the three coordinates of the ion, and
$\avg{\cdots}$ is the classical canonical average in the given environment. The second form of $L$ follows from the
first by integration by parts.

The quantity $L$ is the sum of the three curvatures of the potential felt by the ion, in units of N/m. We call it the
\emph{stiffness} of the environment of the ion. The light isotope has the larger zero-point energy, and the difference
between the isotopes is largest where the environment is stiff. At equilibrium the heavy isotope therefore collects in
the stiffer of two environments A and B:
\begin{equation}
\ln\alpha_{\mathrm{A/B}}=\frac{\hbar^{2}\beta^{2}}{24}\left(\frac{1}{m_l}-\frac{1}{m_h}\right)(L_{\mathrm{A}}-L_{\mathrm{B}}),
\label{eq:alpha}
\end{equation}
where $\alpha_{\mathrm{A/B}}$ is the heavy-to-light isotope ratio in A divided by that in B. For \Kl/\Kh{} at $310$~K, a
stiffness difference of $1$~N/m gives $0.0191\permil$.

Equation~\eqref{eq:WK} turns a quantum question into a classical measurement: $L$ is, up to the factor $\beta$, the mean
square force on the ion, which any classical MD run provides. The expansion is well controlled for \K. For a harmonic
mode the term after $(\beta\hbar\omega)^{2}/24$ is $-(\beta\hbar\omega)^{4}/2880$. Between two environments of similar
stiffness, the relative error of Eq.~\eqref{eq:alpha} is then about $(\beta\hbar\omega)^{2}/30$. This is below $2\%$ for
\K, for which $\beta\hbar\omega\approx0.7$. For lithium it is $12$--$27\%$, and the exact harmonic or path-integral form
should be used.

\subsection{One barrier}\label{sec:barrier}

We now ask how the isotopes differ in the rate constant $k$ for crossing one barrier. Classically, the free energy of
the barrier is the same for both isotopes, and the mass enters only through the dynamics. We describe this by the mass
exponent
\begin{equation}
\mu\equiv-\frac{d\ln k}{d\ln m}. \label{eq:mudef}
\end{equation}
For a small mass difference the inertial part of the isotope effect is $\einert=\mu\ln(m_h/m_l)$. For \Kl/\Kh,
$\ln(m_h/m_l)=0.050$.

Transition-state theory counts every crossing of the barrier top as a success. Its rate is proportional to the thermal
velocity, hence to $m^{-1/2}$, and $\mu=1/2$. This would give $25\permil$ for potassium, about twenty times the offset
of the alga. Friction reduces it, because many crossings are followed by a return [Fig.~\ref{fig:parts}(b)].

Grote--Hynes theory describes this effect for a friction with memory~\cite{Grote1980Stable,Hanggi1990Reaction}. Let
$m\omega_b^{2}$ be minus the curvature of the free-energy profile at the barrier top, and $\hat\zeta(s)$ the Laplace
transform of the friction kernel. The rate constant is the transition-state value $k_{\mathrm{TST}}$ times a
transmission coefficient,
\begin{equation}
k=\frac{\lambda_r}{\omega_b}\,k_{\mathrm{TST}},\qquad
\lambda_r^{2}+\frac{\hat\zeta(\lambda_r)}{m}\,\lambda_r=\omega_b^{2}. \label{eq:gh}
\end{equation}
The reactive frequency $\lambda_r$ is the rate at which the system actually leaves the barrier top. The mass enters in
three ways: through $k_{\mathrm{TST}}$, through the equation for $\lambda_r$, and through the kernel itself if the
surroundings respond differently to a fast light ion and a slow heavy one. The first two are the inertia of barrier
crossing, and the third is a mass-dependent friction. All three are classical and dynamical, and none is of order
$\hbar^{2}$. The division into an inertial and a quantum part therefore does not depend on the friction model.

A simple limit shows the size of the effect. For a friction coefficient $\zeta$ without memory that does not depend on
the ion mass, Eq.~\eqref{eq:gh} reduces to the theory of Kramers~\cite{Kramers1940Brownian}, and
\begin{equation}
\mu=\frac12\left[1-\frac{g}{\sqrt{4+g^{2}}}\right],\qquad g=\frac{\zeta}{m\omega_b}. \label{eq:kramers}
\end{equation}
The exponent falls from $1/2$ at weak friction to about $1/g^{2}$ at strong friction, and it vanishes in the overdamped
limit. For comparison, the exchange of water molecules around aqueous ions has $\mu\approx0.05$ in classical
MD~\cite{Hofmann2012Ion}, which would correspond to $g\approx4$. We use Eq.~\eqref{eq:kramers} only as an illustration.
Where the value matters we compute $\mu$ directly from simulation.

The quantum part follows from Eq.~\eqref{eq:alpha}, applied between the barrier top and the bulk water from which the
ion comes. If the barrier top is stiffer than water, the correction raises the barrier more for the light isotope and
slows it down [Fig.~\ref{fig:parts}(a)]. The isotope effect of barrier $j$ is
\begin{equation}
\begin{split}
\varepsilon_j={}&\mu_j\ln\frac{m_h}{m_l}\\
&-\frac{\hbar^{2}\beta^{2}}{24}\left(\frac{1}{m_l}-\frac{1}{m_h}\right)\left(\Lts_j-\Lw\right).
\end{split} \label{eq:epsj}
\end{equation}
The first term is the inertial part $\einert$ and the second is the quantum part $\eq$. Here $\Lw$ is the stiffness in
bulk water and $\Lts_j$ the stiffness at the barrier top. \rev{The quantum part is $-\ln\alpha_{\ddagger/\mathrm{w}}$ of
Eq.~\eqref{eq:alpha}; the sign changes because $\alpha$ is defined by the heavy isotope and $\varepsilon$ by the light one.}

\paragraph*{What stiffness means at a barrier top.}
A barrier top is not an equilibrium state, and $\Lts$ needs a definition. We first need a \emph{reaction coordinate}
$\xi$, a number that measures how far the step has progressed. We take $\xi=\sum_i c_ir_i$, where $i$ runs over the
Cartesian coordinates $r_i$ of all atoms in the system and the $c_i$ are fixed coefficients. Only the atoms that define
$\xi$ have $c_i\neq0$. In our simulations these are the three \K{} in the filter and the filter atoms that serve as the
position reference (Sec.~\ref{sec:model}). The effective mass of $\xi$ is given by $1/m_\xi=\sum_ic_i^{2}/m_i$, where
$m_i$ is the mass of the atom to which $r_i$ belongs.

The value of $\xi$ changes as the atoms move. Its free-energy profile $W(\xi)$ has a maximum at the barrier top, and we
denote this fixed value of $\xi$ by $\xi^{\ddagger}$. All configurations with $\xi=\xi^{\ddagger}$ form the
\emph{dividing surface} between the two sides of the barrier. It is a plane in the space of all coordinates. The classical
transition-state rate $k_{\mathrm{TST}}$ is the one-way flux through this plane, computed with the classical thermal
density. Following Wigner\rev{~\cite{Wigner1932Uber}}, we compute the same flux with the thermal density
corrected to order $\hbar^{2}$\rev{. This corrected density is the Wigner function, the quantum thermal density written
as a function of positions and momenta~\cite{Wigner1932Quantum,Kirkwood1933Quantum}. We call the result the Wigner rate,
$k_{\mathrm{Wig}}$.} The quantum correction to the rate of one isotope is
$\delta\ln k\equiv\ln k_{\mathrm{\rev{Wig}}}-\ln k_{\mathrm{TST}}$. To order $\hbar^{2}$ it is
(derived in Appendix~\ref{app:Lts})
\begin{equation}
\begin{split}
\delta\ln k=-\frac{\hbar^{2}\beta^{2}}{24}\Big\{&\sum_i\frac{\avgTS{\partial_i^{2}U}}{m_i}
-\beta m_\xi\avgTS{F_u^{2}}\\
&-\sum_i\frac{\avg{\partial_i^{2}U}_{\mathrm{w}}}{m_i}\Big\},
\end{split} \label{eq:dlnk}
\end{equation}
where $\partial_i=\partial/\partial r_i$ and $F_u=\sum_i(c_i/m_i)\,\partial_iU$. The average $\avgTS{\cdots}$ is taken on
the surface and $\avg{\cdots}_{\mathrm{w}}$ with the ion in water. The middle term arises because the surface fixes
$\xi$: motion along this direction is a crossing and not a vibration. Both rates are measured from the ion in bulk water
and not from the neighbouring binding site, because the free energies of the binding sites cancel
(Sec.~\ref{sec:average}). The quantum part of the isotope effect is the difference between the two isotopes,
$\eq=\delta\ln k(m_l)-\delta\ln k(m_h)$.

The stiffness of a labelled ion $t$ is the coefficient of $1/m_t$ in this expression. Differentiating the braces with
respect to $1/m_t$ gives $\Lts_t-\Lw$ with (our derivation, Appendix~\ref{app:Lts})
\begin{equation}
\begin{split}
\Lts_t={}&\avgTS{\textstyle\sum_{a\in t}\partial_a^{2}U}\\
&-\beta\avgTS{2m_\xi F_uA_t-m_\xi^{2}F_u^{2}B_t},
\end{split} \label{eq:Lts}
\end{equation}
where $a$ runs over the three coordinates of ion $t$, $A_t=\sum_{a\in t}c_a\partial_aU$, and $B_t=\sum_{a\in t}c_a^{2}$.

We call the first term the \emph{bare-curvature part}. It is the mean curvature felt by the ion at the barrier top. We
call the second the \emph{surface term}. It corrects the curvature along the direction that crosses the barrier. If
$\xi$ is a coordinate of the ion itself, the surface term replaces the mean curvature along $\xi$ by the curvature
$W''(\xi^{\ddagger})$ of the free-energy profile $W(\xi)$. Equation~\eqref{eq:dlnk} then contains Wigner's tunnelling
correction~\cite{Wigner1932Uber}. If $\xi$ is a collective coordinate, the surface term also contains the force
fluctuations of all other atoms that move with $\xi$, and its value depends on the surface chosen.

Equation~\eqref{eq:Lts} is a transition-state estimate: it corrects the thermal density but not the recrossing. \rev{Like
transition-state theory itself, it depends on the dividing surface, and because the masses enter the dynamics,
the surface of least recrossing can differ between the isotopes.} We therefore evaluate it on several surfaces in Sec.~\ref{sec:results} and report the spread.

\rev{Friction does not change the $\hbar^{2}$ term itself. For a memoryless friction rate $\gamma=\zeta/m$ it reduces the
quantum part at the next order, by a relative amount of about $0.7\,\gamma/\nu_1$, where
$\nu_1=2\pi\kB T/\hbar=2.55\times10^{14}$~s$^{-1}$ at $310$~K. This is small for $\gamma\ll\nu_1$.} In dissipative
quantum transition-state theory~\cite{Pollak1986Transition} the factor $(\beta\hbar)^{2}/24$ is a sum over the Matsubara
frequencies $\nu_n=2\pi n\kB T/\hbar$, the frequencies of the thermal fluctuations of a quantum path. The friction changes the sum to
\begin{equation}
\frac{(\beta\hbar)^{2}}{24}=\sum_{n\ge1}\frac{1}{\nu_n^{2}}\;\longrightarrow\;
\sum_{n\ge1}\frac{1}{\nu_n(\nu_n+\gamma)}. \label{eq:pollak}
\end{equation}
At $310$~K this reduces the curvature along the friction-coupled direction, at the barrier and in the reactant state, by
a factor $0.97$, $0.79$, and $0.32$ for $\gamma=10^{13}$, $10^{14}$, and $10^{15}$~s$^{-1}$. We have not computed
$\gamma$ for the knock-on step, and our quantum values do not include this reduction.

\subsection{A channel as a weighted average of its steps}\label{sec:average}

A channel contains several barriers in series. We first describe it by the classic model of Eyring and
L\"auger~\cite{Eyring1935Activated,Lauger1973Ion}: a chain of binding sites separated by barriers, with at most one ion
in the pore. Each barrier $j$ acts as a resistance $R_j$ for the ion flux,
\begin{equation}
R_j=\frac{1}{\nu_j}\exp\!\left[\beta\left(G^{\ddagger}_j+zeV_{\mathrm{m}}d_j\right)\right]. \label{eq:resist}
\end{equation}
Here $G^{\ddagger}_j$ is the free energy of the barrier top relative to bulk water and $\nu_j$ is the rate prefactor. The
second term in the exponent is the electrical energy of an ion of charge $ze$ at the barrier top, where $V_{\mathrm{m}}$
is the membrane potential, \rev{inside minus outside,} and $d_j$ the fraction of it that drops between the outside and barrier $j$.

Resistances in series add. The steady-state flux of isotope $X=l,h$ between an outside concentration
$c^{\mathrm{o}}_X$ and an inside concentration $c^{\mathrm{i}}_X$ is
\begin{equation}
J_X\propto\frac{P_0\left(c^{\mathrm{o}}_X-c^{\mathrm{i}}_X\,e^{\beta zeV_{\mathrm{m}}}\right)}{\sum_jR_{j,X}}.
\label{eq:series}
\end{equation}
The two terms in the bracket are the one-way influx and efflux. The probability $P_0$ that the pore is empty is shared
by the two isotopes, because they compete for the same pore. In either one-way flux the isotope therefore enters only
through its concentration and the sum of the resistances. From Eqs.~\eqref{eq:epsj} and~\eqref{eq:resist},
$\varepsilon_j=\ln(R_{j,h}/R_{j,l})$, and the isotope effect of the whole channel is
\begin{equation}
\ech=\ln\sum_jw_je^{\varepsilon_j}\approx\sum_jw_j\varepsilon_j,\qquad w_j=\frac{R_{j,l}}{\sum_kR_{k,l}}. \label{eq:weighted}
\end{equation}
Each barrier counts in proportion to its share $w_j$ of the total resistance, that is, to how much it limits the rate.
This is the series result of enzyme kinetics~\cite{Northrop1975Steady,Cleland2005Use,Williams2025Apparent}, applied to a
channel. Four consequences follow.

(i)~The channel effect does not depend on the concentrations of the ion.

(ii)~The binding sites drop out. A deeper site is occupied more often, and the escape from it is slower by the same
factor. In Eq.~\eqref{eq:series} the site energies enter only through $P_0$. Only the barrier tops relative to bulk
water remain. The zero-point energy of the binding sites, which is the quantity most often computed, does not affect the
isotope effect of the flux.

(iii)~The channel effect can depend on voltage, because the weights do. If one barrier limits the rate, $\ech$ is
constant. If two barriers with different $\varepsilon_j$ compete, $\ech$ changes from one value to the other over a
voltage scale of $\kB T/(e|\Delta d|)$ for a monovalent ion, where $\kB T/e\approx27$~mV at $310$~K and $\Delta d$ is the
difference of their electrical distances $d_j$. \rev{A constant channel $\varepsilon$, as assumed in the model fitted to lithium fluxes in
Ref.~\cite{Poet2023Biological}, is independent of voltage only if one barrier limits the rate
[Eq.~\eqref{eq:weighted}].}

(iv)~Influx and efflux carry the same $\ech$. The net flux does not, unless the two sides have the same isotope ratio.
Otherwise its isotope effect contains the bracket of Eq.~\eqref{eq:series} for both isotopes and diverges as the net
flux vanishes. A cell near steady state is in this regime. Cell balances must therefore be written with one-way fluxes
(Sec.~\ref{sec:cell}).

Equation~\eqref{eq:weighted} assumes hops between discrete states, which requires barriers of at least a few $\kB T$.
Exact steady states of a three-site chain with two competing isotopes agree with it to
$0.001\permil$ over $\pm160$~mV (Supplemental Material~\cite{SM}, Sec.~S2).

\subsection{Ions that move together}\label{sec:knockon}

\begin{figure*}
\includegraphics[width=\textwidth]{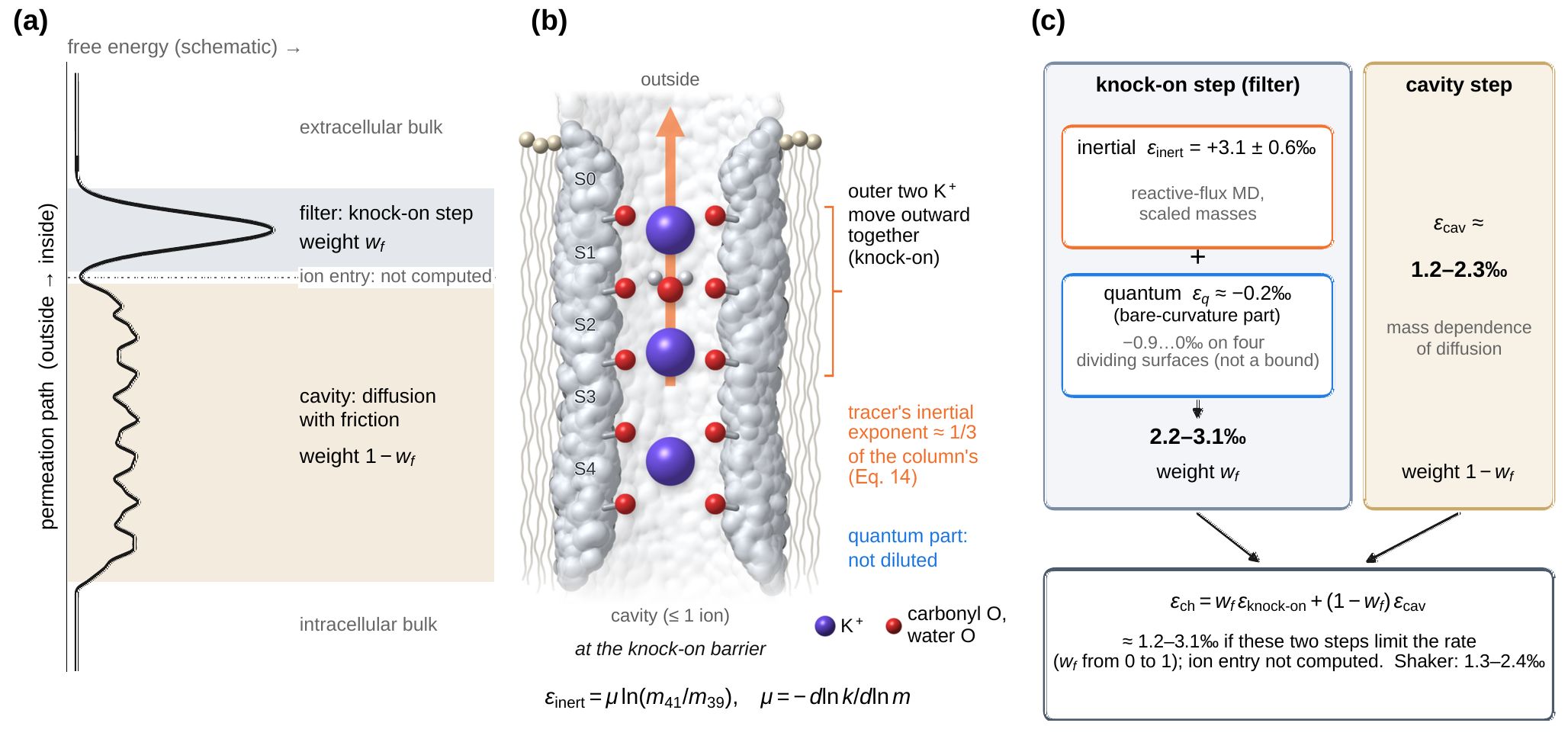}
\caption{\label{fig:path}Where along the permeation path the isotope effect arises. (a)~Schematic free energy along the
path, with the outside at the top. The knock-on step in the filter is a sharp barrier with a share $\wf$ of the rate
limitation. Diffusion through the cavity is a long, low stretch with the share $1-\wf$. Ion entry into the filter was
not computed. (b)~The column of ions at the knock-on barrier (schematic; the arrangement of ions and water follows the
simulation frame of Fig.~\ref{fig:trek}(b), and the protein surface and lipids are drawn for orientation only). The outer
two \K{} move outward with a water molecule between them. The inertial exponent of a labelled ion is about one third of
that of the column [Eq.~\eqref{eq:dilution}]; its quantum part is not diluted. (c)~How the parts combine. The knock-on
step has $\varepsilon_{\text{knock-on}}=\einert+\eq=\koRange\permil$, and the cavity has $\ecav\approx1.2$--$2.3\permil$.
The channel effect is their weighted average [Eq.~\eqref{eq:twostep}]. It is $\chRange\permil$ if these two steps limit
the rate, and $\shRange\permil$ with the filter share $\wf\approx0.08$ measured for the Shaker channel.}
\end{figure*}

\K{} channels hold two or three ions, which move together in single file [Fig.~\ref{fig:path}(b)]. This was first
inferred from flux ratios~\cite{Hodgkin1955Potassium}. Suppose that one ion of the column is labelled. What isotope
effect does it carry when the whole column moves?

\paragraph*{The inertial part is diluted.}
Following Langer~\cite{Langer1969Statistical}, we linearise the dynamics of the column, ions and waters, at the saddle
point of the collective step. Near the saddle the average displacements $\delta\mathbf{r}$ obey
$\mathbf{M}\,\delta\ddot{\mathbf{r}}=-\bm{\Gamma}\,\delta\dot{\mathbf{r}}-\mathbf{H}\,\delta\mathbf{r}$, where
$\mathbf{M}$ is the diagonal matrix of the masses, $\bm{\Gamma}$ the friction matrix, \rev{taken as independent of the masses,}
and $\mathbf{H}$ the matrix of
second derivatives of the potential (the Hessian). The masses enter the rate only through the growth rate $\lambda_+$ of the
unstable mode, the positive root of $\det(\lambda^{2}\mathbf{M}+\lambda\bm{\Gamma}+\mathbf{H})=0$. First-order
perturbation theory in the mass $m_t$ of the labelled ion gives (derived here)
\begin{equation}
\begin{split}
\mu_t\equiv-\frac{\partial\ln k}{\partial\ln m_t}
&=\frac{\lambda_+m_tv_t^{2}}{\mathbf{v}^{T}(2\lambda_+\mathbf{M}+\bm{\Gamma})\mathbf{v}}=s_t\,\mu_{\mathrm{col}},\\
s_t&\equiv\frac{m_tv_t^{2}}{\mathbf{v}^{T}\mathbf{M}\mathbf{v}},\\
\mu_{\mathrm{col}}&\equiv\frac{\lambda_+\,\mathbf{v}^{T}\mathbf{M}\mathbf{v}}{\mathbf{v}^{T}(2\lambda_+\mathbf{M}+\bm{\Gamma})\mathbf{v}}.
\end{split} \label{eq:dilution}
\end{equation}
Here $\mathbf{v}$ is the unstable eigenvector and $v_t^{2}$ the sum of the squares of its components on ion $t$. The
exponent $\mu_{\mathrm{col}}$ is that of the whole column: it describes the change of the rate when all its masses are
scaled together.

Equation~\eqref{eq:dilution} has a simple reading. The labelled ion carries the mass exponent of the column in
proportion to its share $s_t$ of the kinetic energy of the crossing motion. The shares add up to one, and the exponents
of all particles therefore add up to $\mu_{\mathrm{col}}$, for any symmetric friction matrix. In a column of $n$ ions
alone, a labelled ion that takes each of the $n$ positions with equal probability has the average exponent
$\mu_{\mathrm{col}}/n$. This holds for the average. The share is exactly $1/n$ at every single position only if all
positions in the column are equivalent, including their mutual friction. With water molecules in the column, the mass of the ion divided by the total mass is a good
estimate of its share. In a linear model of three ions and two waters \rev{(masses on a line, coupled by springs, with Langevin friction)} it
holds to within $0.2$--$8\%$.

\paragraph*{The quantum part is not diluted.}
For a harmonic system the $\hbar^{2}$ correction to the logarithm of the partition function is
$-(\beta\hbar)^{2}\,\Tr(\mathbf{M}^{-1}\mathbf{H})/24$. This is Eq.~\eqref{eq:WK} summed over all atoms. The trace is the
sum of $H_{ii}/m_i$ over all coordinates, and each mass appears only with the curvature of its own coordinate. Changing
$m_t$ therefore changes only the terms of ion $t$, and the terms of all other atoms cancel between the isotopes. The
inertial part is different: it comes from the single rate $\lambda_+$, which all masses of the column share. The quantum
part of the labelled ion thus depends only on its own curvature at the barrier top, compared with water. How many other ions move with it does not matter. This is
the Bigeleisen--Mayer additivity~\cite{Bigeleisen1947Calculation}. It is exact at this order for a harmonic saddle when
the dividing surface is normal to the unstable mode in mass-weighted coordinates. On a tilted surface the masses of the
atoms that move with the ion, and the couplings to them, enter as well. This is the surface dependence of
Eq.~\eqref{eq:Lts}. Anharmonic barriers add terms that are weighted by the share of the ion in the reaction coordinate,
and these are diluted. Friction adds a term only at order $\hbar^{3}\gamma$.

Collective motion thus suppresses one part of the isotope effect and, at leading order, leaves the other unchanged. The
argument uses only the linearised dynamics at a saddle. It applies to any activated step in which a labelled particle
moves together with others.

\paragraph*{Whole permeation cycles.}
Exact steady states of single-file models with a labelled ion (Supplemental Material~\cite{SM}, Sec.~S2) show how
Eq.~\eqref{eq:weighted} changes when the pore holds several ions. The isotope effect remains a weighted average with
weights that add up to one, although individual weights can become slightly negative at strong driving (down to $-0.07$
in our sample). The binding sites no longer drop out completely, because the labelled ion can wait at a site while other
ions move. In a chain built to resemble TREK-1 the sites carry $3.5\%$ of the weight. Finally, the weights depend on
concentration. At higher concentration permeation shifts to moves of longer columns, which dilutes the inertial part.

\section{Model and simulations}\label{sec:model}

This section defines the simulated system and the quantities we compute. Protocols and parameters are summarised in
Appendix~\ref{app:protocols} and given in full in the Supplemental Material~\cite{SM}.

\paragraph*{The system.}
We simulate mouse TREK-1 (Protein Data Bank entry 6CQ6~\cite{Lolicato2017K}) in a lipid bilayer
[Fig.~\ref{fig:trek}(a)] with $150$~mM KCl, in
total $171{,}441$ atoms, at $310$~K and zero membrane potential. The main force field is Amber14 with TIP3P water and
Joung--Cheatham ions. A second force field from the same family, Amber19 with OPC water and Li--Merz ions, serves as a
check. Both use fixed atomic charges and no electronic polarisation. A third, polarisable force field is used only for
\K{} in water, to estimate the error of this approximation (Sec.~\ref{sec:qresults}).

The selectivity filter is a narrow passage lined by carbonyl oxygens [Fig.~\ref{fig:trek}(b)]. Its binding sites are numbered S0 (outermost) to
S4 (innermost), and a water-filled cavity lies below S4. In an unbiased run of $10$~ns the filter settles with three
\K{} at S0, S2, and S4. No ion hops between sites after that. This is expected, because the barrier of the step
studied here is about $13\,\kB T$ (Sec.~\ref{sec:results}) and is crossed far too rarely to be seen in $10$~ns. We
therefore sample the barrier with a bias and start trajectories from its top, as described below.

\paragraph*{The step.}
We study the concerted outward move of the outer two ions, from S1 and S3 to S0 and S2, while the inner ion stays at S4.
It is the highest barrier we sampled. As reaction coordinate $\xi$ we take the mean axial position of the three filter
ions relative to the mean axial position of the $20$ carbonyl oxygens that line the filter. Axial positions are called
$z$ and increase outward. We obtain the free-energy profile $W(\xi)$, also called the potential of mean force, by
umbrella sampling~\cite{Torrie1977Nonphysical}. In this method a harmonic bias holds the system in a series of narrow
windows along $\xi$, and the mean force in each window gives the slope $W'$. The barrier top $\xi^{\ddagger}$ is the
maximum of $W$, where $W'=0$. The reverse move crosses the same barrier top and has the same isotope effect
(Sec.~\ref{sec:average}).

\paragraph*{The stiffness on a surface.}
The bare curvature of ion $j$ is measured from the forces in the same windows. For the two directions transverse to the
pore the identity in Eq.~\eqref{eq:WK} holds unchanged at fixed $\xi$. For the axial direction, fixing $\xi$ adds a
correction that contains $W'$ and $W''$. Both statements are derived in Appendix~\ref{app:identities}. We average $L$
over the three ions, since a trace isotope occupies each position with equal probability. This gives the bare-curvature
part of Eq.~\eqref{eq:Lts}. The surface term follows from the forces on all atoms that enter the coordinate.

\paragraph*{The inertial part by reactive flux.}
To obtain $\mu$ [Eq.~\eqref{eq:mudef}] without a model of the friction, we use the reactive-flux method of Bennett and
Chandler~\cite{Bennett1977Molecular,Chandler1978Statistical}. It was applied earlier to single ion hops in a
gramicidin-like channel~\cite{Roux1991Ion}. We collect configurations on the dividing surface and draw random thermal
velocities. From each configuration we run the dynamics forward and backward in time and measure
\begin{equation}
k(t)\propto\avg{\dot\xi(0)\left[\Theta\!\left(\xi(t)-\xi^{\ddagger}\right)
-\Theta\!\left(\xi(-t)-\xi^{\ddagger}\right)\right]}, \label{eq:flux}
\end{equation}
where $\Theta$ is the unit step function. The bracket counts a trajectory only if it comes from one side and ends on the
other. After the fast recrossings have died out, $k(t)$ reaches a plateau, which is the rate. Its ratio to the
transition-state value is the transmission coefficient $\kappa$, which Eq.~\eqref{eq:gh} approximates by
$\lambda_r/\omega_b$.

Each configuration is run with the masses of the three filter ions multiplied by $0.5$, $1$, and $2$, using the same
random numbers for the three masses. Much of the statistical noise then cancels in the comparison. The masses of the real
isotopes differ by only $5\%$, which would change the rate by about $1\%$, less than the statistical error. The factor of
four gives a measurable change, and the exponent is the slope of $\ln k$ against $\ln m$ at the physical mass. No
curvature is resolved over this range (Supplemental Material~\cite{SM}, Sec.~S6). Since a trace isotope
is equally likely to be at any of the three positions, its exponent is one third of the exponent for scaling all three
ion masses, $\mu=-\tfrac13\,d\ln k/d\ln m$.

\paragraph*{Choice of surface.}
In exact theory the plateau rate does not depend on the dividing surface, provided that the configurations on it are
sampled at equilibrium and that the plateau is reached before slower motions set in. A good surface recrosses little. It
can be tested with the \emph{committor}~\cite{Bolhuis2002T}, the probability that a trajectory started from a given configuration ends on
the product side. On an ideal surface the committor is $1/2$ for every configuration. We use four surfaces, because the
quantum part depends on this choice [Eq.~\eqref{eq:Lts}]. Each is defined by a coordinate and by the fixed value of this
coordinate on the surface (Table~\ref{tab:surfaces}). The first is $\xi$, defined above. The second, $\xi_{\mathrm{H}}$,
differs from $\xi$ only in its reference, which is the mean position of all heavy atoms of the filter. For these two the
surface lies at the maximum of $W$.

The other two coordinates, $q$ and $q_2$, are weighted sums of the axial positions $z_{\mathrm{out}}$, $z_{\mathrm{mid}}$,
and $z_{\mathrm{in}}$ of the outer, middle, and inner ion, relative to the mean of the carbonyl oxygens. The outer ion has
the largest weight, because its position decides on which side a trajectory ends (Sec.~\ref{sec:inertial}). The weights
come from likelihood fits of the committor to the outcomes of our trajectories~\cite{Peters2006Obtaining}, and $q_2$ is a
later refinement of $q$ (Supplemental Material~\cite{SM}, Sec.~S6). The two surfaces lie where the fitted committor is
$1/2$. The mean forces show that they also lie at the maximum of their free-energy profiles, to within $0.002$~nm
(Supplemental Material~\cite{SM}, Sec.~S7).

\begin{table*}
\caption{\label{tab:surfaces}Dividing surfaces at the knock-on barrier (Amber14, $0$~mV). $z_{\mathrm{out}}$,
$z_{\mathrm{mid}}$, and $z_{\mathrm{in}}$ are the axial positions of the outer, middle, and inner ion relative to the
mean of the carbonyl oxygens. The third column gives the value of the coordinate on the surface. $\kappa$ is the plateau transmission coefficient at normal mass, $\mu$ the mass exponent
of a labelled ion, $\einert=\mu\ln(m_{41}/m_{39})$, and $\eq$ the full quantum part including the surface term. Errors
are standard errors. No surface passes the committor test. The quoted inertial part, $+\eK\permil$, is the \rev{inverse-variance
weighted mean over $\xi$, $q$, and $q_2$ (Sec.~\ref{sec:inertial})}.}
\begin{ruledtabular}
\begin{tabular}{llccccc}
 & Coordinate & Value (nm) & $\kappa$ & $\mu$ & $\einert$ ($\permil$) & $\eq$ ($\permil$) \\ \hline
\rule{0pt}{2.6ex}$\xi$ & mean $z$ of the three ions minus that of the 20 carbonyl O & $-0.277$ & $0.09$ & $0.059\pm0.021$ & $+3.0\pm1.0$ & $-0.89\pm0.03$ \\
$\xi_{\mathrm{H}}$ & as $\xi$, relative to all heavy filter atoms & $-0.066$ & $0.06$ & $0.13\pm0.06$ & $+6.5\pm3.0$ & $+0.00\pm0.04$ \\
$q$ & $z_{\mathrm{out}}+0.196(z_{\mathrm{mid}}-z_{\mathrm{in}})$ & $0.332$ & $0.22$ & $0.045\pm0.018$ & $+2.3\pm0.9$ & $-0.20\pm0.03$ \\
$q_2$ & $1.28z_{\mathrm{out}}+0.48z_{\mathrm{mid}}+0.09z_{\mathrm{in}}$ & $0.103$ & $0.32$ & $0.069\pm0.012$ & $+3.5\pm0.6$ & $-0.59\pm0.03$ \\
\end{tabular}
\end{ruledtabular}
\end{table*}

\paragraph*{Diffusion in the cavity.}
Between the filter and the cell interior the ion diffuses through water, and the mass dependence of this step is
described by $\beta_D\equiv-d\ln D/d\ln m$, where $D$ is the diffusion coefficient. In Eq.~\eqref{eq:weighted} such a
diffusive stretch acts as a resistance proportional to $1/D$. We neglect a possible difference in stiffness between the
cavity and bulk water. We measure $\beta_D$ in bulk water from the
mean-square displacement. In the cavity we hold an ion with a weak spring and infer $D$ from the decay of its position
fluctuations~\cite{Woolf1994Conformational}.

\section{Results}\label{sec:results}

\subsection{The knock-on barrier}\label{sec:profile}

\begin{figure}
\includegraphics[width=0.88\columnwidth]{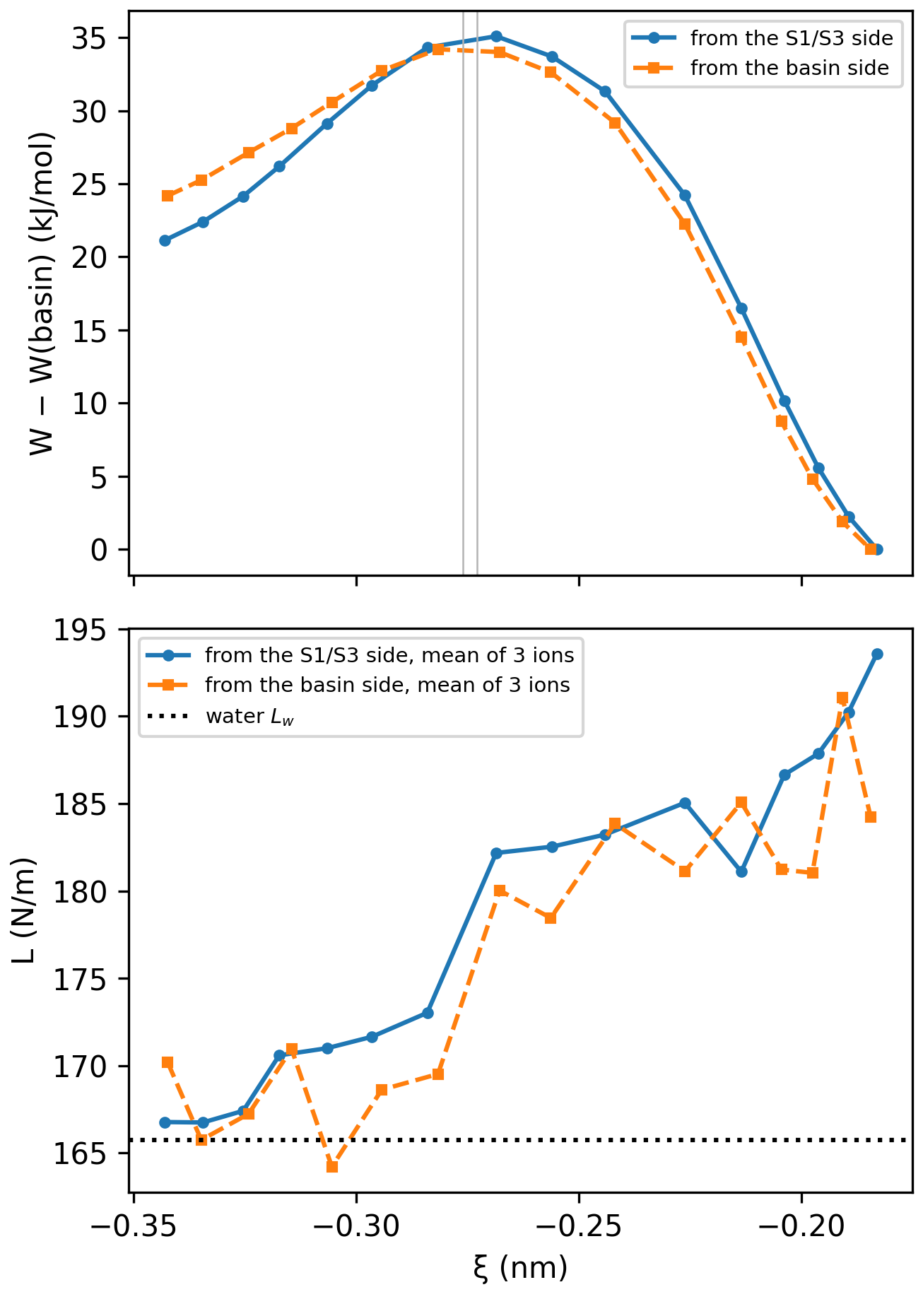}
\caption{\label{fig:barrier}The knock-on barrier from umbrella sampling (Amber14, $0$~mV; $32$ windows of $1.5$~ns).
Solid blue: windows started from the side with ions at S1 and S3. Dashed orange: windows started from the basin with
ions at S0, S2, and S4. Top: free energy relative to the basin, by integration of the mean force. Grey lines: positions
of the barrier top. Bottom: stiffness $L$ averaged over the three ions, with the axial correction of
Eq.~\eqref{eq:idz}. Dotted: stiffness $\Lw$ in water. The difference between the two directions, up to about $10$~N/m,
indicates the uncertainty of a single window.}
\end{figure}

The barrier of the knock-on step is $34\pm1$~kJ/mol, about $13\,\kB T$, above the S0/S2/S4 state
(Fig.~\ref{fig:barrier}). We sampled it from both sides. The two sets of simulations agree on the height, on the
position of the top ($\xi^{\ddagger}=-0.273$ and $-0.276$~nm), and on the arrangement of the ions. Four further chains
of windows with new random seeds confirm the position. Over all six chains $\xi^{\ddagger}=-0.277\pm0.003$~nm (standard
deviation).

A second barrier region, at larger $\xi$, behaves differently. There the two directions follow different arrangements of
the ions, with barriers of $10.7$ and $17.3$~kJ/mol. The coordinate $\xi$ alone does not describe this region, and we do
not use it further (Supplemental Material~\cite{SM}, Sec.~S5).

\subsection{The inertial part}\label{sec:inertial}

\begin{figure*}
\includegraphics[width=0.86\textwidth]{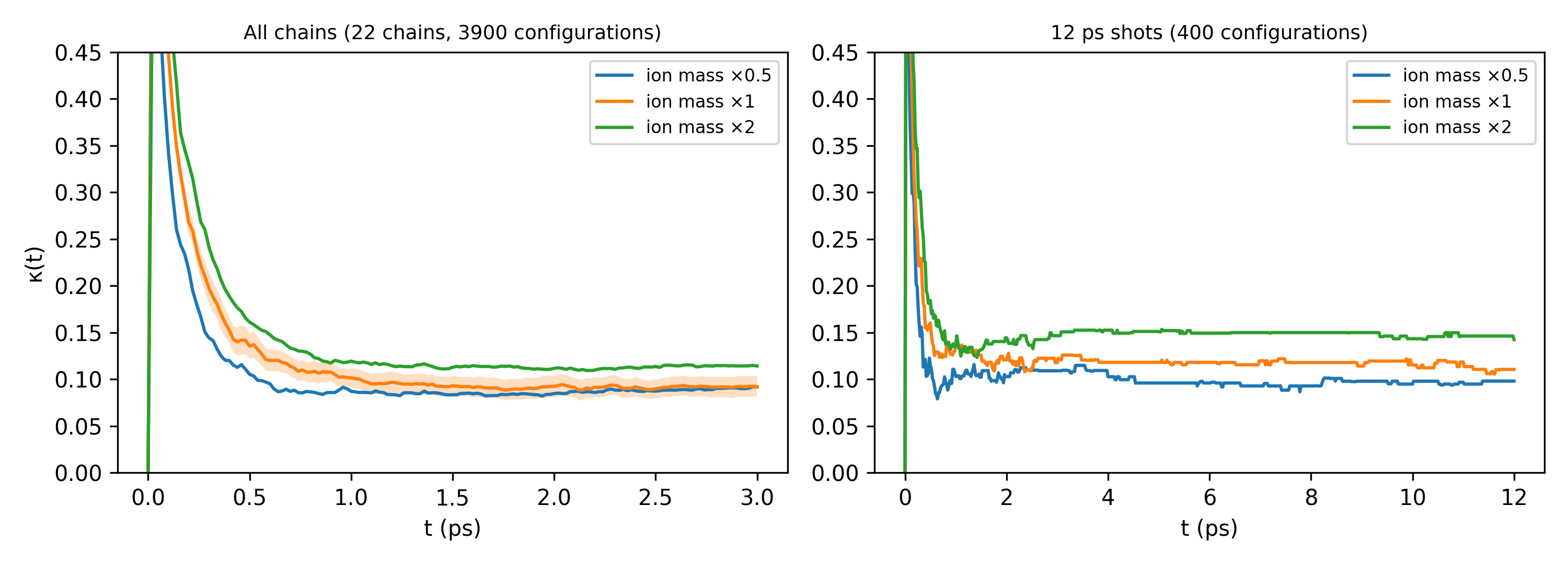}
\caption{\label{fig:kappa}Transmission coefficient $\kappa(t)$ of the knock-on step on the surface
$\xi=\xi^{\ddagger}=-0.277$~nm (Amber14), for the three filter ions at half, normal, and double mass. Each configuration
is run forward and backward with the same random velocities for the three masses. Left: all $3900$ configurations
($22$ chains), up to $3$~ps; band: $\pm1$ standard error at normal mass (jackknife over chains). Right: the $400$
configurations followed to $12$~ps. The value $\kappa(0^{+})=1$ is off scale. On the plateau $\kappa$ rises with mass.
This reduces the mass exponent below its transition-state value.}
\end{figure*}

Figure~\ref{fig:kappa} shows the transmission coefficient [from Eq.~\eqref{eq:flux}] on the surface $\xi=\xi^{\ddagger}$, from $3900$
configurations in $22$ separately started chains. It falls to a plateau within $1$~ps. Most trajectories that reach
the top recross it: on the plateau, read at $2$--$3$~ps, $\kappa=0.088$, $0.092$, and $0.113$ for ion masses
$\times0.5$, $\times1$, and $\times2$. The transmission coefficient thus rises with the mass.

The resulting exponent, $\mu=0.059\pm0.021$, has two contributions. The first is the transition-state value
$\mu_{\mathrm{TST}}=0.119$, measured at $t=0^{+}$. It agrees within $3\%$ with the value $0.122$ expected from the
definition of the coordinate, $\tfrac12\times\tfrac13\times0.73$. Here $\tfrac12$ is the transition-state exponent of
Sec.~\ref{sec:barrier}, $\tfrac13$ is the share of the labelled ion in the three ions, and $0.73$ the share of the ions in $1/m_\xi$. This agreement checks the simulation. It does not test
Eq.~\eqref{eq:dilution}, because the factor $\tfrac13$ is built into the coordinate. The second contribution, from recrossing, is
$-0.060\pm0.021$. It is negative because the heavier ions recross less. Friction thus removes about half of the
transition-state effect but not all of it. A Kramers friction [Eq.~\eqref{eq:kramers}] \rev{chosen to reproduce the measured $\kappa$
would remove much more. On $\xi$, $q$, and $q_2$ it predicts $\mu=0.002$, $0.014$, and $0.025$, below the measured values
by $2.7$, $1.7$, and $3.6$ standard errors. Part of the recrossing comes from the surfaces themselves and not from
friction, and the comparison shows the size of the effect rather than testing a friction model.}

\paragraph*{Dependence on the surface.}
The surface $\xi=\xi^{\ddagger}$ is a poor dividing surface. From only $7$--$18\%$ of its configurations do the forward
and backward trajectories end on opposite sides; an ideal surface would give about half. A likelihood analysis of the
outcomes shows why. The position of the outer ion decides which side a trajectory ends on, and on $\xi=\xi^{\ddagger}$
this position is spread widely. We therefore repeated the calculation on the two surfaces $q$ and $q_2$, with $3000$
configurations each. They recross much less ($\kappa=0.22$ and $0.32$), and their committors are closer to ideal. About
$40\%$ and $48\%$ of the tested configurations have a committor between $0.3$ and $0.7$, against none on $\xi$.

The exponents on the three surfaces agree within error (Table~\ref{tab:surfaces}), as the theory requires (Sec.~\ref{sec:model}). The result is
not an artefact of one coordinate, even though no surface we tried passes the committor test. The surface
$\xi_{\mathrm{H}}$ gives a consistent but much less precise value. \rev{We quote the inverse-variance weighted mean} over $\xi$, $q$, and $q_2$. The
chains on different surfaces share starting states, and their errors are not independent. We therefore assign to the
mean the error of the most precise surface:
\begin{equation*}
\mu=\muK,\qquad \einert=+\eK\permil .
\end{equation*}

\paragraph*{Longer times.}
For the $400$ configurations on $\xi$ that were followed to $12$~ps (Fig.~\ref{fig:kappa}, right), \rev{the change of $\mu$
from $2$--$3$~ps to $6$--$12$~ps is $-0.040\pm0.032$. On $q_2$ we followed a further $3060$ configurations to $12$~ps,
separate from the $3000$ of Table~\ref{tab:surfaces}, in two sets. The first set, of $1020$ configurations, gave a
change of $-0.025\pm0.011$. Before the second set was run, we fixed the rule that the decline counts as confirmed only if
the second set alone gives a change below $-2$ standard errors. It gives $-0.003\pm0.007$, and the decline is
not confirmed. Over both sets, $\mu=0.059\pm0.013$ at $2$--$3$~ps, consistent with the $0.069\pm0.012$ \rev{(averaged over $1$--$6$~ps)} of
Table~\ref{tab:surfaces}, and $0.049\pm0.014$ at $6$--$12$~ps. The change is $-0.011\pm0.006$, and $\mu$ does not
decline further after $6$~ps. We keep the values of Table~\ref{tab:surfaces} and note that the inertial part may be
lower at long times by about $0.5\permil$.}

\paragraph*{Second force field.}
In Amber19, $500$ configurations \rev{on $\xi$} give $\mu=0.009\pm0.071$, or $+0.4\pm3.6\permil$. This agrees with Amber14 only because
its error is large. The dependence of $\mu$ on the force field is therefore not resolved, and it is the largest
systematic uncertainty of the inertial part.

\subsection{The quantum part}\label{sec:qresults}

In bulk water the stiffness felt by \K{} [Eq.~\eqref{eq:WK}] is $\Lw=165.7\pm0.9$~N/m in Amber14. At the knock-on top the bare curvature is
only slightly larger (Fig.~\ref{fig:barrier}, bottom). The six umbrella chains give
\begin{equation*}
\Lts-\Lw=+10.9\pm0.9~\text{N/m},\qquad\eq=-0.21\pm0.02\permil
\end{equation*}
for the bare-curvature part, the first term of Eq.~\eqref{eq:Lts}, converted with Eq.~\eqref{eq:epsj} (standard errors
over chains). The barrier top is a little stiffer than the hydration shell,
and this favours the heavy isotope slightly. The second force field gives $+7.9\pm1.0$~N/m, or $-0.15\pm0.02\permil$. The
two force fields agree on the sign and differ by $3.0\pm1.3$~N/m. They are closely related, however, and the Amber19
chains were started from Amber14 configurations. Their agreement is not an independent confirmation.

The surface term changes this picture, because it depends on the dividing surface. We evaluated Eq.~\eqref{eq:Lts} on
four surfaces (Table~\ref{tab:surfaces}) from the unbiased forces on all atoms that enter each coordinate. \rev{On each
surface the bare part was taken from the same windows as the surface term. It lies between $+9.8$ and $+13.1$~N/m,
consistent with the value above.}

(a)~On $\xi$, the surface term adds $+33.4\pm1.3$~N/m \rev{to a bare part of $+13.1\pm1.4$~N/m. Almost all of the surface term} comes from the force fluctuations of the
carbonyl oxygens, which move with this coordinate. The total is $\eq=-0.89\pm0.03\permil$.

(b)~On $\xi_{\mathrm{H}}$, whose motion is carried almost entirely by the ions, the surface term is $-11.7\pm0.6$~N/m. It
cancels the bare part, \rev{$+11.6\pm2.1$~N/m,} and $\eq=0.00\pm0.04\permil$.

(c)~On $q$, the surface term is small \rev{($+0.6$~N/m, bare part $+9.8$~N/m)}, and $\eq=-0.20\pm0.03\permil$.

(d)~On $q_2$, the surface term adds \rev{$+18.4$~N/m, most of it at the position of the outer ion, to a bare part of
$+12.8$~N/m,} and
$\eq=-0.59\pm0.03\permil$.

The bare-curvature part changes little between these surfaces \rev{($+9.8$ to $+13.1$~N/m)}. The totals, $-0.9\permil$, $0$,
$-0.2\permil$, and $-0.6\permil$, differ by much more than their statistical errors. All four surfaces recross
($\kappa\approx0.1$, $0.06$, $0.2$, and $0.3$), and \rev{Eq.~\eqref{eq:Lts}, as a transition-state estimate, depends on the surface
(Sec.~\ref{sec:barrier}).} No single value is reliable on its own. The spread should not be read as
a bound, although no surface gives a positive value. A quantum rate that does not depend on the surface is needed to
settle the surface term. Ring-polymer molecular dynamics~\cite{Craig2005Refined,Hele2013Derivation} or quantum
transition-state theory with dynamical corrections~\cite{Voth1989Rigorous} could provide it.

The results so far rest on force fields with fixed atomic charges (Sec.~\ref{sec:model}). In these models the electron
clouds do not respond to the field of the ion, which is a source of systematic error. To estimate its size, we repeated
the calculation for \K{} in water with the polarisable force field AMOEBA~\cite{Shi2013Polarizable,Zhang2018Amoeba}, in
which the atoms carry induced dipoles. The stiffness is then $\Lw=113$~N/m (Supplemental Material~\cite{SM}, Sec.~S4).
This is two thirds of the fixed-charge value and close to the $120$--$150$~N/m that we infer from \textit{ab initio}
force constants~\cite{Zeng2019Ab}. The change of $\Lw$, about $50$~N/m, is five times the offset of $11$~N/m found here.
We did not apply this force field to the channel, and how polarisation acts at the barrier top, inside a cage of
carbonyl oxygens, is not known. Even the sign of the bare-curvature part
rests on the fixed-charge description.

\subsection{Diffusion in water and in the cavity}\label{sec:cavity}

\begin{figure*}
\includegraphics[width=0.92\textwidth]{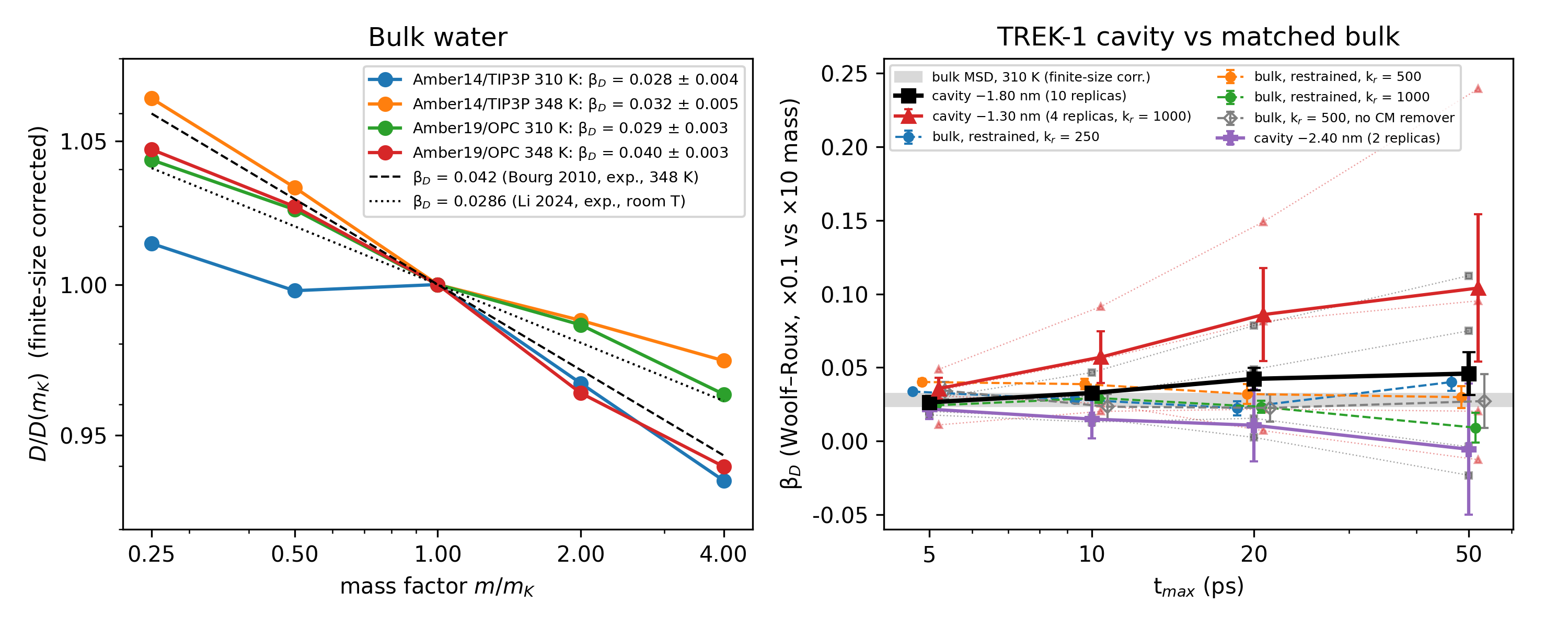}
\caption{\label{fig:mass}Mass dependence of \K{} diffusion. Left: diffusion coefficient in bulk water, corrected for the
finite box and normalised to the mass of K, for two water models and two temperatures ($25$ ions, $100$~ns per run).
Dashed and dotted lines: measured exponents at $348$~K~\cite{Bourg2010Isotopic} and at room
temperature~\cite{Li2024Isotope}. Right: mass exponent $\beta_D$ of a restrained \K{} from its position fluctuations
(Woolf--Roux estimator~\cite{Woolf1994Conformational}), against the integration time $t_{\max}$. Cavity, $1.80$~nm below
the filter centre: ten replicas (black; error scaled by the replica scatter). Cavity, $1.30$~nm: four replicas (red).
Cavity, $2.40$~nm: two replicas (purple). Thin dotted lines: individual replicas. Coloured and grey dashed lines: \K{}
in bulk water with the same estimator at three spring constants $k_r$ (in kJ\,mol$^{-1}$\,nm$^{-2}$), and at $k_r=500$
without removal of the centre-of-mass (CM) motion of the box. Grey band: bulk value at $310$~K from the mean-square
displacement (MSD). Points are shifted slightly in $t_{\max}$ for clarity.}
\end{figure*}

In bulk water at $310$~K the mass exponent of \K{} diffusion is $\beta_D=0.028\pm0.004$ (TIP3P) and $0.029\pm0.003$
(OPC) (Fig.~\ref{fig:mass}). These values agree with the measured $0.0286\pm0.0014$ at room
temperature~\cite{Li2024Isotope}. At $348$~K, OPC gives $0.040\pm0.003$, consistent with the measured
$0.042\pm0.002$~\cite{Bourg2010Isotopic}. At body temperature, diffusion in water thus favours \Kl{} by about
$1.4\permil$. Even a step through water separates the isotopes.

In the cavity the ion diffuses about three times more slowly than in bulk water. We measured $\beta_D$ \rev{with one \K{} ion held by a weak restraint at each of three depths on the pore axis},
$1.30$, $1.80$, and $2.40$~nm below the centre of the filter. \rev{All three lie in the water-filled cavity below the
innermost filter site S4, which is $0.73$~nm below the centre; $1.30$~nm is the cavity site of crystal structures.} The result depends on the integration time $t_{\max}$, the
time up to which the correlation of the ion position is integrated (Fig.~\ref{fig:mass}, right). With $t_{\max}=5$~ps, which covers
only the fast part of the friction, $\beta_D$ is not larger than in bulk water at any of the three depths. At $20$~ps, the comparison time set before the runs were made, the ten replicas at $1.80$~nm give
$0.042\pm0.008$. This is $2.2$ standard errors above the bulk reference from the same estimator, $0.0245\pm0.003$, which
averages over three spring constants, but only $1.0$ above the bulk value for the same spring, $0.032\pm0.007$. The four
replicas at $1.30$~nm give $0.086\pm0.032$, $1.9$ standard errors above the reference. At $2.40$~nm the value,
$0.011\pm0.025$, is consistent with bulk. The excess comes from slow correlations that differ strongly between replicas,
and we do not regard it as established.

\rev{Before the runs we fixed a rule for turning these values into one value for the cavity. If the values of $\beta_D$
at $1.30$ and $1.80$~nm were both at least $2$ standard errors above bulk and agreed with each other, we would use their
mean. If both were within $2$ standard errors of bulk, we would use the bulk value. In any other case we would not choose
a single value but report a range. This last case occurred: at both depths the replicas differ from each other by more
than their errors allow. A measure of this is $\chi^2$ per degree of freedom, which is about $1$ when the replicas
differ only by their statistical errors; it is $5.5$ at $1.80$~nm and $7.8$ at $1.30$~nm. The range runs from the bulk
value to the mean of the six replicas at $1.80$~nm that were available when the rule was set:}
\begin{equation*}
\begin{split}
\beta_{D,\mathrm{cav}}&=0.0245\text{ to }0.046,\\
\ecav&=\beta_{D,\mathrm{cav}}\ln\frac{m_{41}}{m_{39}}=1.2\text{ to }2.3\permil .
\end{split}
\end{equation*}
\rev{The mean of all ten replicas at $1.80$~nm, $2.1\pm0.4\permil$, lies inside this range. The range is a working range
and not an error bar.} The value at $1.30$~nm, $4.3\pm1.6\permil$, lies above it. A real excess
close to the filter, up to about $4\permil$, is not excluded by these runs.

\section{From the channel to the cell}\label{sec:cell}

\subsection{The channel effect}\label{sec:channel}

We now combine the two steps [Fig.~\ref{fig:path}(a)]. Let $\wf$ be the share of the rate limitation that sits in the filter, represented by the
knock-on step, and $1-\wf$ the share of the cavity. To first order, Eq.~\eqref{eq:weighted} gives
\begin{equation}
\ech\approx\wf\,(\einert+\eq)+(1-\wf)\,\ecav . \label{eq:twostep}
\end{equation}
Figure~\ref{fig:path}(c) shows how the parts combine. We do not take $\wf$ from the simulations. Fixed-charge force fields underestimate the conductance of \K{} channels, for
one channel by about a factor of ten~\cite{Lam2023Ion}, and the barrier we find is probably too high. Instead,
Table~\ref{tab:scenarios} lists scenarios. If the cavity limits the rate, the channel effect is $1.2$--$2.3\permil$. If
the knock-on step limits it, the effect is $\koRange\permil$. In the Shaker channel, a well-studied voltage-gated \K{}
channel, only about $8\%$ of the resistance lies in the filter, and most of the rest in the inner
cavity~\cite{DiazFranulic2015Pore}. With this share the range is $\shRange\permil$. Its transfer to TREK-1 is untested: the
same work traces the inner resistance of Shaker to a narrow inner entrance and cavity, and these dimensions differ
between channels~\cite{DiazFranulic2015Pore}.

The overall range, $\chRange\permil$, is conditional. It assumes that the knock-on step is the only rate-limiting step
in the filter. The entry of an ion from the cavity into the filter was not computed. If it is a step of a single ion,
its inertial part is not diluted (Sec.~\ref{sec:knockon}), and the channel effect could exceed $\chHi\permil$. A larger cavity effect close to
the filter could have the same result.

On the surfaces evaluated, the quantum part is the smaller one [Fig.~\ref{fig:parts}(c)]. If the knock-on step limits the rate, it amounts to about
$\qBare\%$ of the inertial part for the bare curvature and up to about $\qMax\%$ for the largest surface value. If the
cavity limits the rate, it is a few per cent of the channel effect or less. Within this model, the channel separates
potassium isotopes mainly through classical dynamics. This need not hold for other ions. For \mbox{$^{6}$Li/$^{7}$Li} the
coefficient in Eq.~\eqref{eq:alpha} is $19$ times larger, and stiffness differences of only $10$--$30$~N/m make the
quantum part comparable to the inertial one.

\begin{table}
\caption{\label{tab:scenarios}Scenarios for the channel effect of TREK-1 from Eq.~\eqref{eq:twostep}, with
$\einert=\eKc\permil$ (standard error $\eKerr\permil$). Low end: $\eq=-0.9\permil$ and $\ecav=1.2\permil$. High end:
$\eq=0$ and $\ecav=2.3\permil$. The rows are scenarios and not predictions, because $\wf$ is not computed.}
\begin{ruledtabular}
\begin{tabular}{lccc}
 & & \multicolumn{2}{c}{$\ech$ ($\permil$)} \\
Rate limited by & $\wf$ & low & high \\ \hline
\rule{0pt}{2.6ex}cavity diffusion & $0$ & $1.2$ & $2.3$ \\
both, as in Shaker & $0.08$ & $\shLo$ & $\shHi$ \\
both equally & $0.5$ & $\hfLo$ & $\hfHi$ \\
knock-on step & $1$ & $\koLo$ & $\koHi$ \\
ion entry (not computed) & unknown & \multicolumn{2}{c}{could exceed $\chHi$} \\
\end{tabular}
\end{ruledtabular}
\end{table}

\subsection{What cell measurements can and cannot show}\label{sec:balance}

The whole range lies at or above the $1.2\permil$ of the alga, but the two numbers are not directly comparable. A cell
offset is not a channel effect. Consider a cell of constant composition. A fraction $\varphi$ of its \K{} influx passes
through channels, and the rest through pathways without isotope effect. An efflux equal to a fraction $f$ of the influx
leaves with isotope effect $\varepsilon_{\mathrm{out}}$, defined for the one-way flux as in Eq.~\eqref{eq:eps}. With $\rev{\mathcal{R}}$ the \Kh/\Kl{} ratio, the balance of each isotope gives
to first order
\begin{equation}
\Delta_{\mathrm{cell}}\equiv\ln\frac{\rev{\mathcal{R}}_{\mathrm{medium}}}{\rev{\mathcal{R}}_{\mathrm{cell}}}
\approx\varphi\,\ech-f\,\varepsilon_{\mathrm{out}} . \label{eq:cell}
\end{equation}
This extends the pump--leak balance of Ref.~\cite{Higgins2022Stable}. The fractions $\varphi$ and $f$ decide how much of
the channel effect remains visible [Fig.~\ref{fig:cell}(a)]. A cell that does not grow and moves all its \K{} through the
same channels in both directions shows no offset at all \rev{if influx and efflux carry the same $\ech$, as they do
in a pore with one ion at a time} (Sec.~\ref{sec:average}). For the alga, suppose that all uptake passes through channels.
A channel effect of $\chRange\permil$ then matches the observed $1.2\permil$ if between $0$ and $\fMax$ of the influx
leaves again through the same channels. The comparison constrains the efflux and says little about $\ech$.

In animal tissues the sign is reversed. The balance gives this sign if \K{} enters mainly through the
Na$^{+}$,\K{}-pump and leaves through channels [Fig.~\ref{fig:cell}(b)]. The offset then bounds the isotope effect of the
efflux pathway. Ji \textit{et al.}\ related it to the membrane potential, with an assumed channel effect of
$1.2\permil$~\cite{Ji2026Potassium}. This value lies within our range. Liver and red blood cells are nevertheless less
enriched than this balance predicts for any value in the range [Fig.~\ref{fig:cell}(c)]. In these cells \K{} may leave
largely by routes other than channels, or the channels present may fractionate less. The pump itself may fractionate, or
the simple balance may fail. In each case the tissues cannot test the channel values computed here (Supplemental
Material~\cite{SM}, Sec.~S9).

\subsection{A direct test}\label{sec:test}

\begin{figure*}
\includegraphics[width=0.92\textwidth]{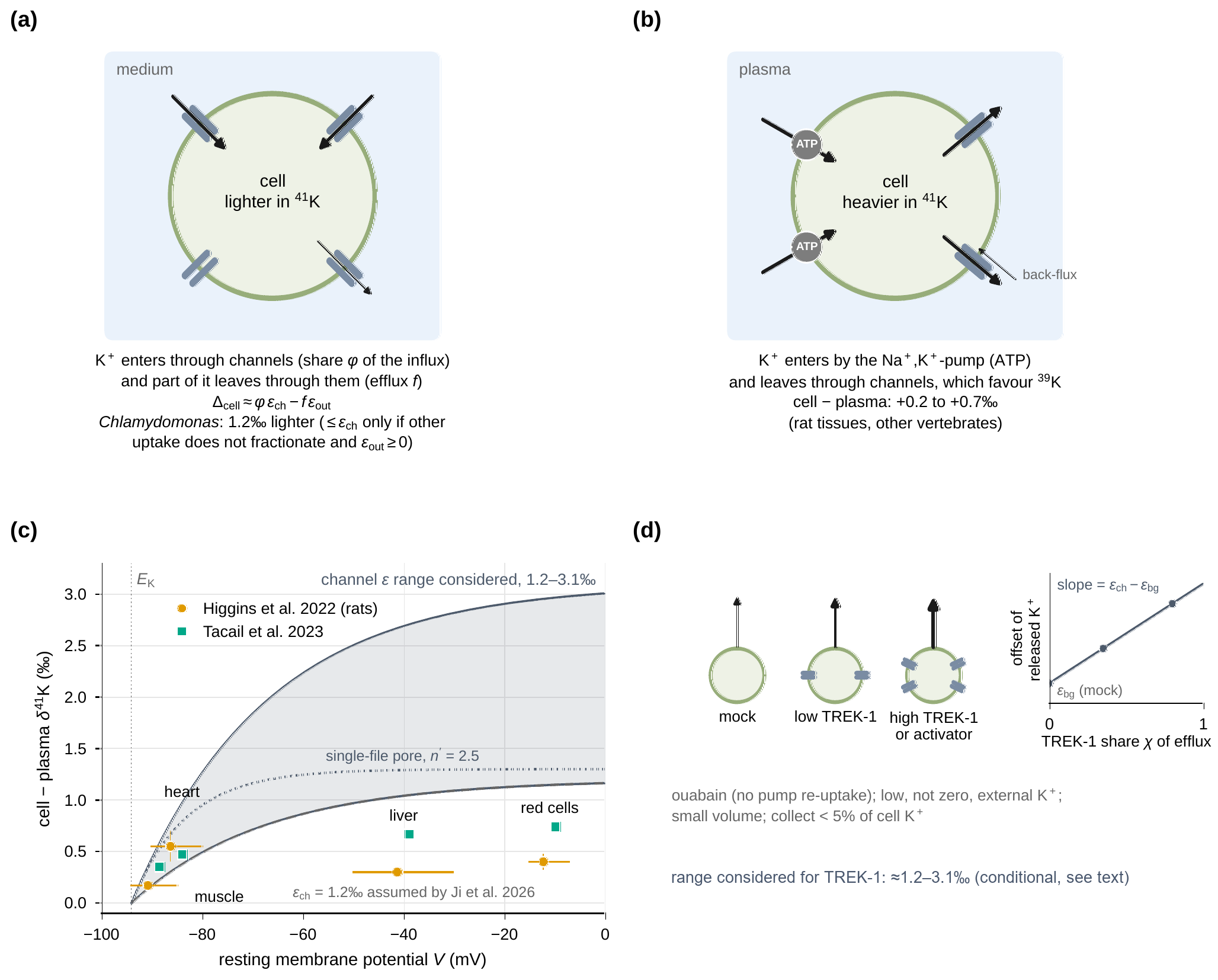}
\caption{\label{fig:cell}From the channel to the cell. (a)~A cell that takes up \K{} through channels (share $\varphi$ of
the influx) and loses part of it through them (efflux $f$) is lighter than its medium [Eq.~\eqref{eq:cell}]. (b)~An
animal cell takes up \K{} by the Na$^{+}$,\K{}-pump and loses it through channels; it is heavier than plasma.
(c)~Offsets between cells and plasma for rat tissues (circles, Ref.~\cite{Higgins2022Stable}, $95\%$ confidence
intervals) and pooled vertebrates (squares, fitted offsets from the model of Ref.~\cite{Tacail2023Diet}), against
approximate resting potentials~\cite{Tacail2023Diet,Ji2026Potassium}. Curves: balance between pump influx and channel
efflux, offset $=\varepsilon\{1-\exp[-n'e(V_{\mathrm{m}}-E_{\mathrm{K}})/\kB T]\}$, where $E_{\mathrm{K}}=-94$~mV is the
equilibrium potential of \K{} and $n'$ the flux-ratio exponent~\cite{Ussing1949Distinction,Hodgkin1955Potassium}. Grey
band: $\varepsilon=\chRange\permil$ with independent ions ($n'=1$); dotted: single-file pore with $n'=2.5$ and
$\varepsilon=1.3\permil$. Liver and red blood cells lie below all curves. (d)~Proposed test, Eq.~\eqref{eq:test}
(schematic).}
\end{figure*}

The channel effect could be tested with cells in which one channel type carries a known and adjustable share $\chi$ of
the \K{} efflux [Fig.~\ref{fig:cell}(d)]. One example is TREK-1 expressed at different levels in a cultured cell line, or
the same cells with and without a TREK-1 activator~\cite{Lolicato2017K}. The \K{} released into the medium is collected
and compared with the \K{} in the cells. The offset of the released \K{} is
\begin{equation}
\Delta=\ln\frac{\rev{\mathcal{R}}_{\mathrm{cell}}}{\rev{\mathcal{R}}_{\mathrm{released}}}\approx\chi\,\ech+(1-\chi)\,\varepsilon_{\mathrm{bg}},
\label{eq:test}
\end{equation}
where $\varepsilon_{\mathrm{bg}}$ is the effect of the background pathways, measured in cells without TREK-1. Here
$\rev{\mathcal{R}}_{\mathrm{cell}}$ is the \Kh/\Kl{} ratio of the \K{} in the cells, and $\rev{\mathcal{R}}_{\mathrm{released}}$ that of the \K{}
released during the collection. It is obtained from the ratio in the medium after subtracting the \K{} the medium
contained at the start. While the composition of the cell has barely changed, the released \K{} is the one-way efflux.
Equation~\eqref{eq:test} is then the definition of $\varepsilon$, Eq.~\eqref{eq:eps}, applied to each efflux pathway in
proportion to its share. \rev{Because each \K{} ion that leaves must be balanced by the movement of another ion, the release
rate can be limited by other conductances. The share $\chi$ is therefore best measured as the TREK-1 fraction of the
\K{} current, for example by whole-cell recording in cells of the same cultures.} $\Delta$ is linear in $\chi$. Its value at
$\chi=0$ is $\varepsilon_{\mathrm{bg}}$, and its slope is $\ech-\varepsilon_{\mathrm{bg}}$, so the two together give
$\ech$. Unlike Eq.~\eqref{eq:cell}, this does not use the balance of the cell, so the fractions $\varphi$ and $f$ are
not needed. The line assumes that $\ech$ and $\varepsilon_{\mathrm{bg}}$ do not change with $\chi$. \rev{Two effects could break
this. More TREK-1 current moves the membrane voltage towards the reversal potential of \K{}, and $\ech$ depends on
voltage if more than one step limits the rate [Sec.~\ref{sec:average}, consequence (iii)]. The voltage should
be measured across the series, and a measurement at two voltages would test this dependence directly. An activator
binds behind the selectivity filter and stabilises the gate in the filter~\cite{Lolicato2017K}, so it may also change
the barriers of the filter.}

\rev{The released \K{} reflects one-way efflux only under four conditions.} The pump must be blocked, so that released \K{} is not taken up again. The external \K{} must
be low, to keep the back-flux small, but not zero, because the filter of these channels can collapse without
\K~\cite{Lolicato2020K}. The collection must stop before about $5\%$ of the cell \K{} has left, while the composition
of the cell has barely changed. \rev{Finally,} the released \K{} must not be swamped by the \K{} of the medium. Ten million
\rev{cells of $1$--$2$~pL at $140$~mM \K{},} in $0.3$~mL at $0.1$~mM \K{}, would meet this requirement: the released \K{} would be $2$--$5$ times that of the medium.
The expected effects of $1$--$3\permil$ are far above the measurement precision of about $0.05\permil$.

The theory makes further predictions that do not depend on the numbers for TREK-1. A voltage dependence of the channel
effect shows that more than one step limits the rate [Eq.~\eqref{eq:weighted}]. A dependence on \K{} concentration is a sign of multi-ion
permeation, because longer columns dilute the inertial part [Eq.~\eqref{eq:dilution}]. For elements with three stable isotopes, such as Mg and Ca,
the quantum and inertial parts follow different mass laws [Eq.~\eqref{eq:epsj}]~\cite{Young2002Kinetic}, and the slope in a three-isotope plot
can help to tell them apart (Supplemental Material~\cite{SM}, Sec.~S9).

\section{Limits and conclusions}\label{sec:limits}

The theory of Sec.~\ref{sec:theory} separates two origins of isotope fractionation that respond differently to collective
motion. The application to TREK-1 shows that both can be estimated from classical simulation. Its numbers have the
following limits.

\paragraph*{The step.}
The knock-on step was computed at $0$~mV for one crystal structure and one occupancy of the filter. Its barrier is
probably too high, which we attribute to the fixed-charge force field. The step is far slower than conduction, and we
have not shown that it carries the current. The mechanism of \K{} conduction, with or without water between the ions, is
itself under debate~\cite{Kopfer2014Ion,Kopec2018Direct,Oster2019Conduction,Mironenko2021Persistent}, and in simulations
it depends on the water model~\cite{Bosio2026Role}. TREK-1 also gates at its filter~\cite{Lolicato2020K}, and channels
of its family sense voltage through ion movement in the filter~\cite{Schewe2016Non}. The filter may therefore behave
differently under voltage.

\paragraph*{The inertial part.}
It rests on one force field, since the result of the second is too imprecise to test it. No dividing surface passes the
committor test, although the values on three surfaces agree. A small decline of $\mu$ at long times, by about $0.5\permil$, is not excluded.

\paragraph*{The quantum part.}
Its value depends on the dividing surface, and even the sign of its bare-curvature part \rev{rests on the fixed-charge
description. Judged by AMOEBA and by \textit{ab initio} force constants, fixed-charge force fields make \K{} in water
$1.1$--$1.5$} times too stiff. If the same held at the barrier
top, the quantum part would be smaller by this factor, and the inertial part would dominate more clearly.

\paragraph*{The rest of the cycle.}
Ion entry into the filter was not computed. We attempted the reverse step, the exit of the inner ion into the cavity, but
it is coupled to shifts of the other ions and did not converge (Supplemental Material~\cite{SM}, Sec.~S10). The cavity
value is limited by slow correlations that differ between replicas. The weights of the steps remain unknown.

Within these limits we draw three conclusions. First, the isotope effect of permeation is the sum of a quantum and an
inertial part, and collective motion dilutes only the inertial one, \rev{at leading order and on a dividing surface normal to
the unstable mode.} Second, at the model knock-on step
of TREK-1 the inertial part, $+\eK\permil$, exceeds the quantum part, $-0.9$ to $0\permil$, on every surface we
evaluated. Third, the isotope offsets between whole cells and their medium, in the alga and in animal tissues
(Sec.~\ref{sec:balance}), constrain the routes by which \K{} enters and leaves more than they constrain the channels. Two calculations would go further: long simulations of the flux of two \K{} masses under
voltage, and a quantum rate that does not depend on the dividing surface. The efflux experiment of Sec.~\ref{sec:test}
would test the channel effect itself.

\begin{acknowledgments}
This work received no specific funding. The simulations were run on a laptop computer and on a shared GPU server
(NVIDIA A100) of the Faculty of Engineering, Ruppin Academic Center, which is available to all faculty members.
\end{acknowledgments}

\section*{Author contributions}
G.F. conceived the project, formulated the model, developed the theory and its derivations, designed and directed the
simulations and their analysis, made the scientific decisions, and wrote the manuscript. Y.B.-A. contributed the
biophysical and biological context and its interpretation, reviewed the derivations, the molecular dynamics procedures
and results, and the data figures, designed and produced the explanatory figures, and reviewed, revised, and edited the
manuscript.

\section*{Conflicts of interest}
The authors declare no competing interests.

\section*{AI Use Disclosure}
The authors used Claude (Anthropic; model Claude Opus 5.5 in Claude Code) as a research assistant. It was used for
literature search, drafting of derivations, simulation and analysis code, figure scripts, the design of the explanatory
figures (Figs.~\ref{fig:parts}, \ref{fig:trek}, \ref{fig:path}, and~\ref{fig:cell}), and drafting and editing of the
text. \rev{Every derivation was checked by the authors. The main results were also re-derived independently from their
statements alone and tested against exact or numerical results.}
Every reference was resolved from its identifier and checked against the sentence that cites it. The data figures were produced with
Python scripts written with the assistance of Claude. The explanatory figures (Figs.~\ref{fig:parts}, \ref{fig:trek},
\ref{fig:path}, and~\ref{fig:cell}) were drawn by hand by Y.B.-A. from drafts made with the assistance of Claude; the
protein image in Fig.~\ref{fig:trek}(a) was rendered with UCSF ChimeraX~\cite{Meng2023UCSF}. No generative AI image tool was used. The authors directed this work, reviewed
and edited all content, and take full responsibility for it.

\section*{Data availability}
The data that support the findings of this article are openly available on Zenodo~\cite{Frenkel2026Code}. The record contains the simulation inputs, the simulation, analysis and figure scripts, the
processed data behind every figure and table, and the raw output of the server runs (sampled ion positions and forces,
reactive-flux shots and run metadata). Full atomic trajectories were not stored.

\appendix

\section{Derivation of the stiffness at a barrier top}\label{app:Lts}

We derive Eqs.~\eqref{eq:dlnk} and~\eqref{eq:Lts}. The reactant is the ion in bulk water (subscript w), because the free
energies of the binding sites cancel (Sec.~\ref{sec:average}).

\paragraph*{Thermal density.}
To order $\hbar^{2}$ the thermal phase-space density is
$e^{-\beta\mathcal{H}}(1+\hbar^{2}\Omega)$~\cite{Wigner1932Quantum,Kirkwood1933Quantum}. \rev{It is the Wigner function
of the operator $e^{-\beta\hat H}$, a function of the positions and momenta together that takes the place of the
classical density $e^{-\beta\mathcal{H}}$.} Here $\mathcal{H}$ is the classical Hamiltonian, $p_i$ are the momenta
\rev{conjugate to the coordinates $r_i$}, and
\begin{equation}
\begin{split}
\Omega={}&-\frac{\beta^{2}}{8}\sum_i\frac{\partial_i^{2}U}{m_i}+\frac{\beta^{3}}{24}\sum_i\frac{(\partial_iU)^{2}}{m_i}\\
&+\frac{\beta^{3}}{24}\sum_{ij}\frac{p_ip_j}{m_im_j}\,\partial_i\partial_jU.
\end{split} \label{eq:chi}
\end{equation}
The rate $k_{\mathrm{TST}}$ is the one-way flux through the plane $\xi=\xi^{\ddagger}$ for the classical density
$e^{-\beta\mathcal{H}}$, divided by the population of the reactant. Following Wigner~\cite{Wigner1932Uber},
\rev{the Wigner rate $k_{\mathrm{Wig}}$ is the same ratio computed with the Wigner function in place of
$e^{-\beta\mathcal{H}}$.} \rev{The flux is the integral of $\dot\xi\,\Theta(\dot\xi)$
over the phase-space points on the plane, where $\dot\xi=\sum_ic_ip_i/m_i$ is the velocity of $\xi$ and the step
function $\Theta$ keeps only forward crossings. We define two averages with the classical density:
$\avg{g}_{\mathrm{flux}}$ over the plane, with the weight $\delta(\xi-\xi^{\ddagger})\,\dot\xi\,\Theta(\dot\xi)\,
e^{-\beta\mathcal{H}}$, and $\avg{g}_{\mathrm{w}}$ over the reactant (ion in water), with the weight $e^{-\beta\mathcal{H}}$. With the
corrected density the flux is multiplied by $1+\hbar^{2}\avg{\Omega}_{\mathrm{flux}}$ and the population by
$1+\hbar^{2}\avg{\Omega}_{\mathrm{w}}$. Since $\ln(1+x)=x+\mathcal{O}(x^{2})$,}
$\delta\ln k=\ln k_{\mathrm{\rev{Wig}}}-\ln k_{\mathrm{TST}}=\hbar^{2}(\avg{\Omega}_{\mathrm{flux}}-\avg{\Omega}_{\mathrm{w}})
\rev{{}+\mathcal{O}(\hbar^{4})}$.

\paragraph*{Average over momenta.}
We use mass-weighted coordinates $\tilde r_i=\sqrt{m_i}\,r_i$ \rev{and momenta $\tilde p_i=p_i/\sqrt{m_i}$, with
$\tilde\partial_i=\partial/\partial\tilde r_i=\partial_i/\sqrt{m_i}$. In these variables the kinetic energy is
$\sum_i\tilde p_i^{2}/2$: every momentum component has the same thermal variance $1/\beta$, and a rotation of the axes
leaves this unchanged. The plane $\xi=\xi^{\ddagger}$ has the unit normal $n_i=\sqrt{m_\xi}\,c_i/\sqrt{m_i}$, whose
length is $1$ by the definition of $m_\xi$.} Let $\dnor\rev{{}=\sum_in_i\tilde\partial_i}$ be the derivative along
the normal and $\gtan$ the gradient within the plane, that is, along its tangential directions. We write
$\Lambda=\sum_i\partial_i^{2}U/m_i=\dnor^{2}U+\gtan^{2}U$ and use $\sum_i(\partial_iU)^{2}/m_i=(\dnor U)^{2}+|\gtan U|^{2}$.
\rev{Both are sums over all directions in mass-weighted coordinates (the Laplacian and the squared gradient), split
into the normal and the in-plane parts.}

\rev{The momentum along the normal is $\Pnor=\sum_in_i\tilde p_i$, and $\dot\xi=\Pnor/\sqrt{m_\xi}$. Because $\xi$ is
linear in the coordinates, $\dot\xi$ depends only on the momenta. The flux weight therefore factorises into a momentum
part, $\Pnor\Theta(\Pnor)\exp(-\beta\sum_i\tilde p_i^{2}/2)$, and a position part, $\delta(\xi-\xi^{\ddagger})e^{-\beta U}$,
which defines the surface average $\avgTS{\cdots}$ of Eq.~\eqref{eq:dlnk}.} The flux weights $\Pnor$ by
$\Pnor\,e^{-\beta\Pnor^{2}/2}$ for $\Pnor>0$. This gives $\avg{\Pnor^{2}}=2/\beta$, twice the equilibrium value. The
other components keep $1/\beta$\rev{, so that $\avg{\tilde p_a\tilde p_b}_{\mathrm{flux}}=(\delta_{ab}+n_an_b)/\beta$.
The first two terms of Eq.~\eqref{eq:chi} do not contain the momenta. The third is
$(\beta^{3}/24)\sum_{ab}\tilde p_a\tilde p_b\,\tilde\partial_a\tilde\partial_bU$, and its flux average is
$(\beta^{2}/24)(\Lambda+\dnor^{2}U)$. Added to the first term, $-(\beta^{2}/8)\Lambda$, it gives
$-(\beta^{2}/12)\Lambda+(\beta^{2}/24)\dnor^{2}U$}. Then
\begin{equation}
\begin{split}
\avg{\Omega}_{\mathrm{flux}}={}&-\frac{\beta^{2}}{12}\avgTS{\Lambda}
+\frac{\beta^{3}}{24}\avgTS{(\dnor U)^{2}+|\gtan U|^{2}}\\
&+\frac{\beta^{2}}{24}\avgTS{\dnor^{2}U}.
\end{split} \label{eq:chiflux}
\end{equation}

\paragraph*{Average over positions.}
Integration by parts within the plane gives $\beta\avgTS{|\gtan U|^{2}}=\avgTS{\gtan^{2}U}$. \rev{It is allowed because
$\xi$ is linear: a shift within the plane keeps a configuration on the plane, and the weight $e^{-\beta U}$ vanishes far
away. Along each in-plane direction $a$, therefore, $\int(\tilde\partial_a^{2}U)e^{-\beta U}=\beta\int(\tilde\partial_aU)^{2}
e^{-\beta U}$.} The same step is not possible along the normal, because the plane fixes $\xi$, and the term
$(\dnor U)^{2}$ remains. \rev{In Eq.~\eqref{eq:chiflux} the in-plane terms now add to
$(-\tfrac{1}{12}+\tfrac{1}{24})\beta^{2}\avgTS{\gtan^{2}U}$, and the terms with $\dnor^{2}U$ to
$(-\tfrac{1}{12}+\tfrac{1}{24})\beta^{2}\avgTS{\dnor^{2}U}$. Both coefficients are $-\beta^{2}/24$, and}
Equation~\eqref{eq:chiflux} becomes
\begin{equation}
\avg{\Omega}_{\mathrm{flux}}=-\frac{\beta^{2}}{24}\left[\avgTS{\Lambda}-\beta\avgTS{(\dnor U)^{2}}\right].
\label{eq:chiflux2}
\end{equation}
In the reactant all directions are free. \rev{The momenta have their equilibrium distribution,
$\avg{\tilde p_a\tilde p_b}=\delta_{ab}/\beta$, so the third term of Eq.~\eqref{eq:chi} averages to $(\beta^{2}/24)\Lambda$
and, with the first, gives $-(\beta^{2}/12)\Lambda$. Integration by parts along every direction gives
$\beta\avg{\sum_i(\partial_iU)^{2}/m_i}_{\mathrm{w}}=\avg{\Lambda}_{\mathrm{w}}$, and therefore}
$\avg{\Omega}_{\mathrm{w}}=-(\beta^{2}/24)\avg{\Lambda}_{\mathrm{w}}$. \rev{The reactant region ends at the plane.
Integration by parts along the normal produces a boundary term there. It is proportional to the mean force along the
normal on the plane, and hence to $W'(\xi^{\ddagger})$, and it} vanishes when the plane is at the maximum of $W$. With
$\dnor U=\sqrt{m_\xi}\,F_u$ \rev{(from $n_i$ and $\tilde\partial_i$ above)}, the difference
\rev{$\hbar^{2}(\avg{\Omega}_{\mathrm{flux}}-\avg{\Omega}_{\mathrm{w}})$} is Eq.~\eqref{eq:dlnk}.

\paragraph*{Derivative with respect to the mass.}
The classical \rev{position} averages \rev{(weight $e^{-\beta U}$)} do not contain the mass, and the plane, that is, the
coefficients $c_i$, is held fixed. The mass $m_t$ of the labelled ion enters through \rev{the terms $\partial_a^{2}U/m_t$
of the two sums over $i$ in Eq.~\eqref{eq:dlnk}, where $a$ runs over the three coordinates of ion $t$, and through}
$F_u$ and $m_\xi$, with $\partial F_u/\partial(1/m_t)=A_t$ and $\partial m_\xi/\partial(1/m_t)=-m_\xi^{2}B_t$
\rev{(from $1/m_\xi=\sum_ic_i^{2}/m_i$)}. \rev{The two sums give
$\avgTS{\sum_{a\in t}\partial_a^{2}U}-\avg{\sum_{a\in t}\partial_a^{2}U}_{\mathrm{w}}$. The second average is $\Lw$, the
stiffness of the ion in water defined in Eq.~\eqref{eq:WK}. For the middle term,}
\begin{equation}
\frac{\partial(m_\xi F_u^{2})}{\partial(1/m_t)}=2m_\xi F_uA_t-m_\xi^{2}F_u^{2}B_t ,
\label{eq:dmass}
\end{equation}
and \rev{with the factor $-\beta$ of the middle term} the derivative of the braces in Eq.~\eqref{eq:dlnk} is
$\Lts_t-\Lw$ with Eq.~\eqref{eq:Lts}. Multiplied by
$-(\hbar^{2}\beta^{2}/24)(1/m_l-1/m_h)$ it gives, to first order in the mass difference, the quantum term of
Eq.~\eqref{eq:epsj}.

\paragraph*{Limits of validity.}
The result holds to order $\hbar^{2}$ for a plane at the maximum of $W$, with $\xi$ linear in the coordinates. Every
crossing of the plane is counted as a reaction, and neither recrossing nor its quantum corrections are included. In one
dimension it is the correct rate at order $\hbar^{2}$ for a parabolic barrier. For an anharmonic barrier the exact rate
has further terms of order $\hbar^{2}$, from the third and fourth derivatives of the potential at the
top~\cite{Pollak2022Expansion}.

\section{Curvatures from forces at fixed reaction coordinate}\label{app:identities}

\rev{The bare-curvature part of Eq.~\eqref{eq:Lts} needs the mean curvature $\avgTS{\nabla_j^{2}U}$ of the potential
at the ion. A simulation provides forces, not second derivatives, and it samples the top only under the umbrella bias.
This appendix gives the curvature in terms of forces at fixed $\xi$.} Here $\xi=\sum_ic_iz_i$ is the coordinate of
Sec.~\ref{sec:model}, \rev{where $z_i$ is the coordinate of atom $i$ along the pore axis,} with $c_j=1/n$ for each of
the $n=3$ ions and $-1/N_{\mathrm{O}}$ for each of the $N_{\mathrm{O}}=20$ carbonyl oxygens. The force on ion $j$ without
the umbrella bias is $\mathbf{F}_j=-\nabla_jU$, and $\avg{\cdots}_\xi$ is the average at fixed $\xi$\rev{, with the
weight $e^{-\beta U}\delta(\xi(\mathbf{r})-\xi)$}. Because the bias depends on the coordinates only through $\xi$, it
does not change these averages. For the directions $x_j$ and $y_j$ transverse to the pore,
\begin{equation}
\avg{\partial_{x_j}^{2}U+\partial_{y_j}^{2}U}_\xi=\beta\avg{F_{x_j}^{2}+F_{y_j}^{2}}_\xi, \label{eq:idxy}
\end{equation}
and for the axial direction $z_j$,
\begin{equation}
\avg{\partial_{z_j}^{2}U}_\xi=\beta\avg{F_{z_j}^{2}}_\xi+\frac{W''-\beta W'^{2}}{n^{2}}, \label{eq:idz}
\end{equation}
with the slope of the free-energy profile given by the mean force,
\begin{equation}
W'=n\avg{\partial_{z_j}U}_\xi. \label{eq:meanforce}
\end{equation}
\rev{The factor $n$ arises because $\xi$ is the mean of the $n$ ion positions: moving ion $j$ alone by $n\,d\xi$ changes
$\xi$ by $d\xi$.}
The sum of Eqs.~\eqref{eq:idxy} and~\eqref{eq:idz} is the bare curvature of ion $j$. \rev{At the barrier top $W'=0$,
and the correction to the axial force variance is $W''(\xi^{\ddagger})/n^{2}$.} These identities extend the
force-variance identity without constraint~\cite{Butler1998Configurational,Jepps2000Microscopic} and the mean-force
formula~\cite{Otter2000Thermodynamic} by one order.

\paragraph*{\rev{Derivation of Eqs.~\eqref{eq:idxy}--\eqref{eq:meanforce}.}}
The probability density of $\xi$ is $\rho(\xi)=Z^{-1}\!\int e^{-\beta U}\delta(\xi(\mathbf{r})-\xi)\,d\mathbf{r}$, where
$\mathbf{r}$ denotes all coordinates and $Z$ is the normalisation. The free-energy profile is $W=-\kB T\ln\rho$. The delta
function does not contain $x_j$ or $y_j$. Integration by parts in these variables then proceeds as without the
constraint\rev{: $\int(\partial_{x_j}^{2}U)\,e^{-\beta U}\delta\,d\mathbf{r}=\beta\int(\partial_{x_j}U)^{2}e^{-\beta U}\delta\,
d\mathbf{r}$, because $\partial_{x_j}e^{-\beta U}=-\beta(\partial_{x_j}U)e^{-\beta U}$ and the boundary terms vanish where
$e^{-\beta U}$ does. The same holds for $y_j$,} and Eq.~\eqref{eq:idxy} follows. For the axial direction, linearity of $\xi(\mathbf{r})$ gives
$\partial_{z_j}\delta(\xi(\mathbf{r})-\xi)=-(1/n)\,\partial_\xi\delta(\xi(\mathbf{r})-\xi)$. \rev{Hence
$\rho'=Z^{-1}\!\int e^{-\beta U}\partial_\xi\delta\,d\mathbf{r}=-nZ^{-1}\!\int e^{-\beta U}\partial_{z_j}\delta\,d\mathbf{r}$.}
Integrating by parts once \rev{in $z_j$}, we find $\rho'=-\beta n\rho\avg{\partial_{z_j}U}_\xi$, which\rev{, with
$W'=-\kB T\rho'/\rho$,} is Eq.~\eqref{eq:meanforce}. There is no Jacobian term because
$\xi$ is linear. Integrating $\partial_{z_j}^{2}U\,e^{-\beta U}\delta$ by parts now also differentiates the delta
function\rev{. Moving one $\partial_{z_j}$ from $\partial_{z_j}^{2}U$ onto $e^{-\beta U}\delta$ gives two terms. The
derivative of $e^{-\beta U}$ gives $\beta(\partial_{z_j}U)^{2}$, the force variance. The derivative of the delta function,
$-(1/n)\partial_\xi\delta$, can be taken outside the integral as $(1/n)\,d/d\xi$ acting on
$\rho\avg{\partial_{z_j}U}_\xi=\rho W'/n$. Together,}
\begin{equation}
\rho\avg{\partial_{z_j}^{2}U}_\xi=\beta\rho\avg{F_{z_j}^{2}}_\xi+\frac1n\frac{d}{d\xi}\!\left(\frac{\rho W'}{n}\right).
\label{eq:axialstep}
\end{equation}
With $\rho'=-\beta W'\rho$ the last term is $\rho(W''-\beta W'^{2})/n^{2}$, and Eq.~\eqref{eq:idz} follows.

\paragraph*{\rev{Test of Eqs.~\eqref{eq:idxy}--\eqref{eq:meanforce}.}}
\rev{In practice the unbiased forces on the ions are recorded in each umbrella window and averaged at fixed $\xi$. $W'$
is taken from the bias, and $W''$ from finite differences of $W'$ (Supplemental Material~\cite{SM}, Sec.~S3).}
For three coupled particles whose Laplacian is known exactly, the procedure recovers the transverse part to $1.4\%$ and
the total to $3.6\%$ with $10^{4}$ samples per bin, and the error falls with the number of samples (Supplemental
Material~\cite{SM}, Sec.~S4\rev{\,C}). In the simulations, Eq.~\eqref{eq:meanforce} serves as a check. The slope of $W$ from the
bias and the slope from the atomic forces agree within a few per cent.

\section{Simulation protocols}\label{app:protocols}

Full details are in the Supplemental Material~\cite{SM}, Secs.~S3--S8.

\paragraph*{General.}
Simulations use OpenMM~\cite{Eastman2023Openmm} with particle-mesh Ewald electrostatics~\cite{Essmann1995Smooth}. The
Amber14 combination is ff14SB~\cite{Maier2015Ff}, lipid17 (an update of Ref.~\cite{Dickson2014Lipid}),
TIP3P~\cite{Jorgensen1983Comparison}, and Joung--Cheatham ions~\cite{Joung2008Determination}. The Amber19 combination is
ff19SB~\cite{Tian2019Ff}, lipid21~\cite{Dickson2022Lipid}, OPC~\cite{Izadi2014Building}, and the ions of
Ref.~\cite{Sengupta2021Parameterization}. A Langevin integrator with friction $1$~ps$^{-1}$ keeps the temperature at
$310$~K~\cite{Zhang2019Unified}. \rev{In the channel runs (equilibration, umbrella sampling, and the harvesting of starting points) hydrogen masses are
repartitioned to $3$~amu, which allows $4$~fs steps~\cite{Hopkins2015Long}; all other runs use physical hydrogen masses
and $2$~fs steps.} Runs that measure dynamics, namely the reactive-flux trajectories and the mobility runs, are at
constant energy and with physical hydrogen masses.

\paragraph*{Umbrella sampling.}
The knock-on barrier is covered by windows $0.01$~nm apart with a bias \rev{force constant} of
$40{,}000$~kJ\,mol$^{-1}$\,nm$^{-2}$ and
$1.5$~ns per window, run in both directions. Four replicas across the top use windows $0.005$~nm apart and $2$~ns per
window. The first $0.2$~ns of each production run is discarded.

\paragraph*{Reactive flux.}
Configurations are collected under a stiff restraint at $\xi^{\ddagger}$ at intervals of $2$ or $10$~ps. Trajectories
last $3$--$12$~ps in each time direction with a step of $2$~fs. The exponent $\mu$ comes from a straight-line fit of
$\ln k$ against $\ln m$ over the three masses\rev{, $\mu=-\tfrac13\,d\ln k/d\ln m$ (Sec.~\ref{sec:model})}, with $k$ averaged over $2$--$3$~ps for $\xi$ and over $1$--$6$~ps for $q$
and $q_2$\rev{, where $\mu$ is flat over the whole $6$-ps shots (Supplemental Material~\cite{SM}, Sec.~S6)}. Errors are from a jackknife over chains and a bootstrap over configurations, and the larger is quoted. The
flux at $t=0$ reproduces the \rev{free-particle value of $\avg{|\dot\xi|}$, $\sqrt{2\kB T/\pi m_\xi}$,} to within $3\%$ for all masses.

\paragraph*{Mobility.}
Bulk diffusion is measured for $25$ \K{} with masses $0.25$ to $4$ times that of K, in runs of $100$~ns, with the
finite-size correction of Ref.~\cite{Yeh2004System}. In the cavity the ion is held by a harmonic restraint, with masses
$\times0.1$\rev{, $\times1$,} and $\times10$, and $D=\mathrm{var}(z)/\tau$, where $\tau$ is the integral up to $t_{\max}$ of the normalised
position autocorrelation function~\cite{Woolf1994Conformational}.

\bibliography{refs,sm}
\newcommand{\smpages}{21}
\clearpage
\newcount\smpage
\smpage=0
\loop\ifnum\smpage<\smpages
\advance\smpage by 1
\null\thispagestyle{empty}%
\edef\smdo{\noexpand\AddToShipoutPictureFG*{\noexpand\put(0,0){\noexpand\includegraphics[page=\the\smpage]{supplement.pdf}}}}\smdo
\clearpage
\repeat

\end{document}